\documentclass[12pt]{article}

\usepackage[utf8]{inputenc}
\usepackage[T1]{fontenc}
\usepackage{fix-cm}
\usepackage[english]{babel}

\usepackage[letterpaper, margin=1in, headheight=13.6pt]{geometry}

\usepackage{amsmath}
\usepackage{amssymb}
\usepackage{amsthm}
\usepackage{physics}

\usepackage{graphicx}
\usepackage{xcolor}
\usepackage{booktabs}
\usepackage{tabularx}
\usepackage{subcaption}
\usepackage{siunitx}

\usepackage{float}
\usepackage[section]{placeins}
\usepackage{floatpag}

\usepackage[round,authoryear]{natbib}
\setcitestyle{maxnames=2,minnames=1}
\usepackage[colorlinks=true, urlcolor=blue, citecolor=blue]{hyperref}

\usepackage{enumerate}
\usepackage{comment}

\theoremstyle{plain}
\newtheorem{theorem}{Theorem}[section]
\newtheorem{lemma}[theorem]{Lemma}

\newtheorem*{theorem*}{Theorem}

\theoremstyle{definition}

\theoremstyle{remark}
\newtheorem{remark}[theorem]{Remark}

\newcommand{\commentout}[1]{}

\newcommand{\iid}{\; \overset{\mathrm{iid}}{\sim} \;}

\newcommand{\E}{\mathbb{E}}
\newcommand{\R}{\mathbb{R}}
\newcommand{\N}{\mathbb{N}}
\renewcommand{\P}{\mathbb{P}}
\newcommand{\calF}{\mathcal{F}}
\newcommand{\calP}{\mathcal{P}}
\newcommand{\calQ}{\mathcal{Q}}
\newcommand{\one}{\boldsymbol{1}}
\newcommand{\diff}{\,\mathrm{d}}

\newcommand{\KL}[2]{D_{\mathrm{KL}}\!\left(#1 \,\middle\|\, #2\right)}
\newcommand{\gammamin}{\gamma^-}
\newcommand{\gammamax}{\gamma^+}

\newcommand{\UMP}{\text{\textsc{ump}}}
\newcommand{\NML}{\text{\textsc{nml}}}
\newcommand{\UI}{\text{\textsc{ui}}}

\newcommand{\GRO}{\text{\textsc{gro}}}
\newcommand{\cond}{\text{\textsc{c}}}

\newcommand{\FN}{\text{\textsc{fn}}}
\newcommand{\TUR}{\text{\textsc{tur}}}

\renewcommand{\geq}{\geqslant}
\renewcommand{\leq}{\leqslant}
\graphicspath{{fig/}}

\title{E-values for Contingency Tables Revisited}
\author{Yongqi Wang\thanks{Centrum Wiskunde \& Informatica (CWI), \texttt{yongqi.wang@cwi.nl; sebastian.arnold@cwi.nl; pdg@cwi.nl}} \and Sebastian Arnold\footnotemark[1] \and Francesca Giuffrida \thanks{Leiden University, \texttt{giuffrida@lorentz.leidenuniv.nl; pdg@math.leidenuniv.nl}} \thanks{IMT School for Advanced Studies Lucca, \texttt{francesca.giuffrida@imtlucca.it}} \and Peter Gr{\"u}nwald\footnotemark[1] \footnotemark[2] \and Thorsten Dickhaus \thanks{University of Bremen, \texttt{dickhaus@uni-bremen.de
}}}

\begin{document}
\maketitle
\begin{abstract}
	We study e-values for testing association in $2\times2$ contingency tables, both for a single table and for tables that arrive sequentially. For a single table, we find that the e-variable proposed by \citeauthor{TLG24Generic}, despite its prior-growth optimality for paired data, performs poorly, and that universal inference does worse still, whereas a two-sided version of the {\em uniformly most powerful (UMP) conditional e-variable\/} performs much better. An extensive simulation study shows that, when tables arrive sequentially and the success probability remains fixed, after handling the first table with the UMP e-variable, both the Turner e-variable and a Bayes mixture of conditional e-variables do perform very satisfactorily. The Turner e-variable is asymptotically superior and cheaper to compute, so we recommend it as the default for this case. If success probabilities may change between batches while the odds ratio stays fixed --- as e.g.\ in multi-center trials --- we recommend mixture conditional e-variables which remain unaffected, whereas the Turner e-variable loses its power. We illustrate the methods on replication data on the principle of double effect in moral psychology.
\end{abstract}

\section{Introduction}
Over the last few years, e-variables and e-processes have attracted increasing interest in the statistical community as new, safe methods for assessing statistical evidence; they are especially attractive when we aim to combine evidence across different studies or outcomes, and accumulate statistical evidence sequentially over time; see, e.g.~\cite{GHK24Safe,RGVS23Gametheoretic} and especially the recent \citep{RW25Hypothesis}; all terminology we use below is explained at length in this
comprehensive introductory monograph.

In this paper, we study and propose different e-variables and e-processes for analyzing $2\times 2$ contingency tables, a problem which traces back as far as the field of statistics itself. Such a table is defined by two group sizes, $n_a$ and $n_b$, counts $Y_g \in \{0,\ldots, n_g\}$ for $g \in \{a,b\}$, where we can write $Y_g = \sum_{i=1}^{n_g} X_i^g$. According to the null hypothesis, the outcomes in both groups are i.i.d.\ Bernoulli with the same parameter $\P(X_i^g=1) = \theta$, where $\theta$ is an unknown nuisance parameter, making the null composite. According to the alternative the parameter varies across the groups: outcomes within each group $g$ are i.i.d.\ Bernoulli with parameter $\theta_g$. Surprisingly, despite e-values being a vastly developing research field, it turns out that there is still a lot unknown concerning the design of optimal e-variables and e-processes for this simple yet fundamental problem.
At first, this statement may seem to contradict
\cite{TG23Exact,TLG24Generic}, who have derived the GRO e-variable for a given contingency table and simple given alternative $(\theta_a,\theta_b)$, and then, by putting a prior $W$ on $(\theta_a,\theta_b)$, derive an e-process for data arriving sequentially in small batches for composite alternatives. Here GRO means `growth-optimal', the standard and best researched optimality criterion for e-variables. However, when we used this \emph{Turner e-variable} for analysis of a particular table (reproduced as Table~\ref{tab:motivation-table-introduction} below) taken from \cite{DSS+12How}, the results (reproduced as Table~\ref{tab:results-motivation-table-introduction} below) were extremely disappointing. The p-value based on Fisher's exact test for this table equals $0.00282$, which strongly suggests that the outcomes depend on the group membership, whereas a sophisticated use of the Turner e-variable gives $4.11$ (usually we perceive e-values larger than $10$ or $20$ as conclusive). Especially worrying was that $p$-to-$e$ calibrators --- automated methods blind to the underlying model assumptions which should be easily beatable by e-variables taking these assumptions into account --- already gave substantially larger e-values than Turner. The 43 other tables considered by \cite{DSS+12How} gave qualitatively similar results as Table~\ref{tab:motivation-table-introduction}; for brevity we omit these.
\paragraph{Motivation and contribution.}
Clearly, something is off. The purpose of this paper is to analyze the setting in detail and provide better e-variables. We first do this for the \emph{one-shot} case. Here \emph{better} means that our e-variables should, at the same time, achieve substantially higher standard statistical power and higher {\em e-power\/} than Turner's: the reason we also require the latter is that we aim for e-variables that remain useful in the \emph{sequential} setting, in which, based on initial results (tables), one may decide to perform additional studies, leading to additional tables, and we want to compute the joint evidence of all tables observed so far (of course this \emph{optional continuation} is one of the main reasons for using e-variables in the first place \citep{GHK24Safe}).
Indeed, we also provide better e-processes for this \emph{sequential case}, where, it turns out, we explicitly need to distinguish between the first and subsequent tables.
\begin{table}[h]
	\centering
	\begin{tabular}{lll}
		\toprule
		  & a   & b \\
		\midrule
		1 & 192 & 674 \\
		0 & 506 & 2370 \\
		\bottomrule
	\end{tabular}
	\caption{Data provided by \cite{DSS+12How} for $n_a=698$ participants in group $a$, and $n_b=3044$ participants in group $b$. The groups $a$ and $b$ indicate a certain difference in the genotype of the participants, and the outcomes indicate whether some studied phenotype was present (1) or absent (0).}
	\label{tab:motivation-table-introduction}
\end{table}
Throughout the paper, we focus on the case that no minimal clinically relevant effect size (e.g.\ the log odds ratio, $\delta = \log \frac{\theta_a (1-\theta_b)}{(1-\theta_a)\theta_b}$) can be given in advance; in other words, the alternative consists of all $\theta_a,\theta_b$ with $\theta_a \neq \theta_b$ (but see Section~\ref{sec:conclusion}).

\paragraph{Main conclusions.}
We find that, for the one-shot case, instead of the Turner e-variable one should use a \emph{conditional e-variable} \citep{HG26Evalues} with a certain degenerate prior on the log odds $\delta$ which has a \emph{uniformly most powerful} property. This is also the best choice for the first table in a sequential setting, but it is not a good choice for any subsequent table. Then, the original Turner e-variable and the conditional e-variable, now both equipped with a prior that is the posterior based on previous data and that thus has `learned' about $\delta$, both perform well; which of the two is better depends on whether the nuisance parameter $\theta$ remains constant over tables (Turner is preferable) or, as can happen in several practical settings, can change over time (conditional is better). Notably, other off-the-shelf methods (universal inference, p-to-e-calibration-with-multiplication) now do turn out to be noncompetitive compared to these choices.

Our findings provide insights and lessons that, we venture, extend far beyond contingency tables, namely to the general setting in which the data of each individual study come as a batch (which can be a contingency table, but also a z-score, an unordered set of data points, and so on) and `sequential' refers to sequences of batches, not individual data points. Namely: a good choice of e-variable for an initial study may be quite a bad choice for subsequent studies, and vice versa; for initial studies, the choice of prior can matter a lot and optimizing (e-) power should take precedence over learning parameters in the alternative; and, even though an e-variable may be growth-optimal in one context, it may at the same time perform quite badly in just slightly different contexts.

In the remainder of this introduction, we introduce the conditional e-variables and then both the one-shot and the sequential settings and results in more detail.
\subsection{The conditional e-variable and e-process}
Recently, \cite{GLH+26Optimal} and \cite{HG26Evalues} have studied e-values for situations where the null is an exponential family and the alternative a union of exponential families, all of which sharing the same sufficient statistic(s). In such a setting, the likelihood ratio between the alternative and the null, both conditioned on the sufficient statistic, becomes an e-variable. Such
\emph{conditional e-variables} are attractive alternatives to GRO e-values since they are easy to compute and asymptotically nearly growth-optimal in the sense that the difference in expected growth in comparison to the theoretically optimal GRO e-variable remains bounded as the sample size increases (while the expected growth of the GRO e-variable itself increases linearly). Contingency tables are an instance of this setting, since both the null hypothesis of no association and the alternative hypothesis, restricted to a single log odds ratio $\delta$, may be represented as one-dimensional exponential families, both having the probability of the total number of ones as their mean-value (`nuisance') parameter, and both having the total number of successes as a sufficient statistic.

We will thus investigate such e-variables, which indeed are relatively easy to compute: resource-intensive operations like a loop over all contingency tables with given marginal counts can be avoided, which is helpful when many e-values have to be computed simultaneously as for example in the case of genome-wide association studies. A similar type of conditional e-variable for the $2 \times 2$ setting, slightly different from the ones we consider here, was already proposed, under the name \emph{microcanonical e-variable} (drawn from a statistical-physics interpretation), by \cite{GGG26Testing}. While that paper did not provide any conclusive experiments, it did serve as inspiration for the present one.

Conditional e-variables are generalizations of conditional likelihood ratios; specifically, instantiated to our contingency table model, they generalize the conditional likelihood ratio for sequences of paired data as used already by Wald in his sequential probability ratio test for two proportions \citep{Wal47Sequential} and the conditional Bayes factors used by, for example, \cite{PP94case}.
Indeed, what we call the conditional (mixture) e-variable in Table~\ref{tab:results-motivation-table-introduction} is just such a conditional Bayes factor. The novelty of our approach is the use of a degenerate prior for the first table (see below), a nonstandard extension to the sequential setting, the realization that they are interpretable as e-variables with provably (by the results of \cite{HG26Evalues}) good theoretical properties, and an empirical study showing that they also perform well in practice.

\subsection{The one-shot setting}
There are several differences between the setting of Table~\ref{tab:motivation-table-introduction} and the setting in which Turner has GRO status; most importantly, Table~\ref{tab:motivation-table-introduction} features \emph{highly different} group sizes, and the alternative is {\em composite}. Using a spread-out prior over the parameters, as Turner does, is not necessarily the best strategy for a relatively small sample, and, as will be seen, this largely explains the bad behavior.
\commentout{}
\commentout{}
\begin{table}[t]
	\centering
	\begin{tabular}{ll}
		\toprule
		Method                            & E-value \\
		\midrule
		Turner (naive)                    & 1 \\
		Turner (split)                    & 4.11 \\
		UI (mixture)                      & 0.0687 \\
		Fisher $f$-calibrated             & 10.087 \\
		Fisher $g$-calibrated             & 17.83 \\
		Conditional (mixture)             & 7.83 \\
		Conditional (UMP-2,$\alpha=$0.05) & 37.33 \\
		Conditional (UMP-2,$\alpha=$0.01) & 42.92 \\
		\bottomrule
	\end{tabular}
	\caption{Different e-values for the data in Table~\ref{tab:motivation-table-introduction}.}
	\label{tab:results-motivation-table-introduction}
\end{table}
Table~\ref{tab:results-motivation-table-introduction} compares Turner's e-value to several other ones (precise definitions and explanations in Sections~\ref{sec:preliminaries} and~\ref{sec:oneshot}). The first two are well-known, generic methods: A standard version of the \emph{universal inference (UI) e-variable} proposed by \citet{WRB20Universal}, and the e-variable obtained by calibrating Fisher's exact p-value into an e-value by a so-called \emph{p-to-e-calibrator}, which maps any p-value to an e-value, see \cite{VW21Evalues}. The UI e-variable is easy to compute and very broadly applicable, but also known to be overly conservative, as it also turns out to be the case in our example where we obtain a useless value of $0.0687$ (see Table~\ref{tab:results-motivation-table-introduction}). There exist many valid p-to-e calibrators, and there are no guidelines as to which one to use in which situation, so we consider just two standard ones: the functions $g(p) := 1/\sqrt{p}-1$ and $f(p) = (1-p + p \log p)/(p (- \log p)^2)$. The first calibrator
$g$ turns Fisher's exact $p=0.00282$ into an e-value of $17.83$, which seems quite reasonable. However, $g$ has the property that it could vanish to $0$ with nonzero probability, making it useless (or at best: highly risky \citep{RW25Hypothesis}) for optional continuation scenarios, for which, as indicated above, we insist our e-values perform well as well.
\commentout{}
For that reason, we prefer the other standard calibrator $f$ (which cannot reach $0$), providing e-value $f(0.00282)= 10.087$, which we regard as a baseline:
one would expect that knowledge about the setting/model should allow one to design improved e-variables. Indeed this happens:
\commentout{}
Table~\ref{tab:results-motivation-table-introduction} gives the conditional e-values in two versions. The first of these, \emph{Conditional (mixture)}, based on mixing over $\delta$, is still not great, but the second, \emph{Conditional (UMP-2)}, which puts all mass on a single $\delta$ (details explained in the next section), performs remarkably well on our table.
We have calculated the e-variable types listed in Table~\ref{tab:results-motivation-table-introduction} on the 43 other tables of \cite{DSS+12How} as well, and consistently find that UMP-2 shows the best behavior among all e-variables whenever the evidence is strong enough for this to matter at all (we explain this further in Section~\ref{sec:oneshot}).
Thus, we simply conclude that it is the method of choice for the one-shot scenario, in which we get a single table `thrown at us' and have to analyze it.

\subsection{The sequential setting}

\begin{figure}[b]
	\centering
	\includegraphics{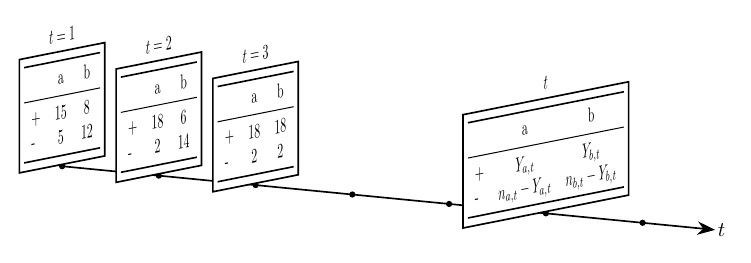}
	\caption{Tables of different sizes and group-size ratios arriving sequentially over time.}
	\label{fig:sequential-tables}
\end{figure}

In this setting, tables of potentially different sizes and group-size ratios arrive one after the other (Figure~\ref{fig:sequential-tables}). We may now consider separate e-variables for each table, which are \emph{sequential} in the sense that their definition may be informed by previously observed data. Throughout this paper, we assume that all tables are statistically independent. Hence, the sequential e-values $S_1, S_2, \ldots$ corresponding to tables $B_1, B_2, \ldots$ may be multiplied to form an \emph{e-process} $M_1, M_2, \ldots$ with $M_t = \prod_{\ell=1}^t S_{\ell}$ which has the property that, for any stopping time $\tau$, $M_{\tau}$ is itself an e-variable. Hence, we may engage in \emph{optional continuation}~\citep{GHK24Safe}: after each table, we are free to stop or to continue with a further one.

While e-processes are a more general notion, whenever in this paper we use the term `e-process', it is constructed by multiplying sequential e-variables and therefore also a supermartingale.

In this setting, we do not expect UMP-2 to work well, since its prior on $\delta$ for the $j$-th table is not informed by the previously observed $j-1$ tables: there is no \emph{learning} of $\delta$. In contrast, both Turner's e-process and the process based on the conditional \emph{mixture} do allow for learning, by setting the prior for the $j$-th study (on $\delta$ in the conditional case, on $(\theta_a,\theta_b)$ in Turner's case) equal to the Bayesian posterior of the previous study. Indeed, our experiments confirm that continuing to use UMP-2 for any table beyond the first is not advisable: once the first batch has been handled by UMP-2, either the Turner or conditional mixture e-variables should be used for the subsequent ones, so that the e-value after $t$ tables is given by multiplying one UMP-2, and $t-1$ Turner or conditional mixture e-variables. Indeed, they behave remarkably similarly in all practically relevant regimes: the Turner e-variable is never substantially worse, and the conditional one is slightly ahead only for small effect sizes. Asymptotically, the Turner e-variable is superior, since its loss relative to the optimal oracle e-variable grows only logarithmically in the number of batches, whereas that of the conditional approach grows linearly (albeit with an extremely small slope coefficient for small effects); as it is also cheaper to compute, we recommend Turner's approach after all as the default for the batches after the first one --- but only provided that the nuisance parameter (marginal distribution of the total number of 1s in both groups) remains fixed over time. This distinction is important. A key property of conditional e-variables is their robustness to changes in the underlying event rates over time, as long as the odds ratio remains fixed --- an assumption that is relevant in various applications, for example in multi-center clinical trials, in trials conducted during a pandemic, or in A/B tests with drifting baseline rates. In such scenarios, the conditional mixture e-variable is the clear winner over the Turner e-variable, which lacks this robustness and, as our simulations in Section~\ref{sec:changing-means} show, performs very poorly under such temporal variation. Our overall recommendation for sequentially arriving batches is thus to handle the first batch with UMP-2, and the subsequent batches with the Turner e-variable if the success probabilities can be assumed fixed, and with the conditional mixture e-variable otherwise.

\paragraph{Contents.}
The remainder of this paper is structured as follows: in Section~\ref{sec:preliminaries}, we introduce notation and all e-values of interest in a rigorous manner. In Section~\ref{sec:oneshot} we explain the results underlying Table~\ref{tab:results-motivation-table-introduction}, and more generally, the one-shot case, in detail. In Section~\ref{sec:seq}, we introduce the general setting when batches (sub-tables) arrive sequentially, and then compare the performance of the proposed e-variables in simulations in Section~\ref{sec:comparison}. Section~\ref{sec:changing-means} then considers the more general setting in which the underlying means may vary across batches. We illustrate our methods using a real-world experiment in Section~\ref{sec:case-study}, before concluding with a discussion.

The appendix contains supplementary material. Appendix~\ref{app:table} reports the e-values for the simulated one-shot tables of Section~\ref{sec:oneshot}; Appendix~\ref{app:figures} collects large figures of the simulation studies; Appendix~\ref{app:cond-II} describes an alternative version of the conditional e-process Bayes Cond-II. Appendix~\ref{app:NML} presents a normalized maximum likelihood alternative to the Bayesian mixture; Appendix~\ref{app:minimal-effect-size} explains how a minimum clinically relevant effect size could be incorporated; and Appendices~\ref{app:mix-how}--\ref{app:mixture-integrals} describe how the conditional mixture e-variables are computed efficiently, also for large tables.

\section{Preliminaries and notation}\label{sec:preliminaries}

\subsection{Statistical model}\label{sec:model}

We consider binary data from two independent groups, denoted by $a$ and $b$, and suppose that, in each stream, data are i.i.d.\ Bernoulli with parameters $\theta_a$ and $\theta_b$, respectively, i.e.\
\begin{equation}\label{eq:bernoulli-data-streams}
	X_{1}^a,X_{2}^a,\ldots \iid \mathrm{Ber}({\theta_a}) \quad \text{and} \quad
	X_{1}^b,X_{2}^b,\ldots \iid \mathrm{Ber}({\theta_b})\,,
\end{equation}
for $(\theta_a,\theta_b)\in \Theta=(0,1)^2$.
We are interested in testing the null hypothesis of no association
\begin{equation}\label{eq:null-hypothesis}
	\calP: \theta_a=\theta_b=\theta_0, \quad \theta_0\in (0,1)\,.
\end{equation}

We abbreviate the Bernoulli distribution with parameter $\theta_a$ by $P_{\theta_a}$, and let $P_{(\theta_a,\theta_b)}$ be the distribution of a bivariate Bernoulli vector with independent components and parameters $\theta_a,\theta_b$. We denote by $p_{\theta_a}$ and $p_{(\theta_a,\theta_b)}$ the corresponding densities, and use the same notation for multiple outcomes, naturally extended by the i.i.d.\ assumption. We write the null hypothesis at \eqref{eq:null-hypothesis} equivalently as $\calP=\{P_{(\theta_0,\theta_0)}\mid \theta_0\in (0,1)\}$.

In Section~\ref{sec:changing-means}, we generalize the current setting to allow the underlying success probabilities to vary over time while maintaining a fixed log odds ratio.

\subsection{E-variables for a single batch/table}\label{sec:single-e}
Recall that an \emph{e-variable} for $\calP$ is a nonnegative test statistic $S$ such that $\E_P[S]\leq 1$, for all $P \in \calP$. In the following, we will introduce various different e-variables for the testing problem at hand. For the sake of clarity, we assume firstly that we have one single batch of data available, and explain in Section~\ref{sec:seq} how to derive e-processes and compute e-values if data arrive in batches over time.

Assume then that we observe a batch of data consisting of observations $X_1^g, \ldots, X_{n_g}^g\in \{0,1\}$, for $n_g\geq 1$ and $g=a,b$. We denote by $Y_{a}=\sum_{i=1}^{n_a} X_i^a$ and $Y_{b}=\sum_{i=1}^{n_b} X_i^b$ the number of ones (successes) in group $a$ and $b$, respectively, and let $n=n_a+n_b$, and $N_1=Y_{a}+Y_{b}$.

\paragraph{The Turner e-variables.}
For arbitrary fixed $(\theta_a,\theta_b)\in \Theta$, \cite{TLG24Generic} show that
\begin{equation}\label{eq:GRO}
	S_{\GRO (\theta_a,\theta_b)}
	=\frac{p_{\theta_a}((X_i^a)_{i=1}^{n_a})}{p_{\theta_0}((X_i^a)_{i=1}^{n_a})} \cdot \frac{p_{\theta_b}((X_i^b)_{i=1}^{n_b})}{p_{\theta_0}((X_i^b)_{i=1}^{n_b})}, \quad \text{for }\theta_0 = \frac{n_a}{n}\theta_a+ \frac{n_b}{n}\theta_b\,,
\end{equation}
is the GRO e-variable with respect to the simple alternative $Q=\{P_{(\theta_a,\theta_b)}\}$, see \citet[Theorem 1]{TLG24Generic}.
Note that
\begin{equation}\label{eq:GRO-b}
	S_{\GRO (\theta_a,\theta_b)}= s_{\GRO (\theta_a,\theta_b)}(Y_a,Y_b)
\end{equation}
for some fixed function $s$, i.e.\ the e-value depends on the original outcomes only through their counts.
However, often we do not want to test $\calP$ against the simple alternative $Q=\{P_{(\theta_a,\theta_b)}\}$ but rather against the full alternative
\begin{equation}\label{eq:alternative-hypothesis}
	\calQ=\{P_{(\theta_a,\theta_b)}\mid (\theta_a,\theta_b)\in \Theta, \theta_a\neq \theta_b\}\,.
\end{equation}

For this case, \cite{TLG24Generic} propose to consider a prior $W$ over $\Theta$ under which $\theta_a$ and $\theta_b$ are independent. Thus, $W$ decomposes into sub-priors $W_{a}, W_{b}$ such that $\theta_a \sim W_{a}$ and $\theta_b \sim W_{b}$ are independent. We can then write $P_{W_{g}}=\int P_{\theta_g} \diff W_g (\theta_g)$ for $g \in \{a,b\}$. By convexity of the Bernoulli model, we have $P_{W_{g}} = P_{\bar\theta_g}$ for some $\bar\theta_g$, for $g \in \{a,b\}$.
\cite{TLG24Generic} then calculate the GRO e-variable relative to this simple alternative $(\bar\theta_a,\bar\theta_b)$. We denote the corresponding \emph{Turner e-variable} by $S_{\TUR (W)}$. In case $n_a=n_b=1$, this coincides with the GRO e-variable relative to $W$, but in all other cases, as long as $W$ is non-degenerate, it does not,
since if $n_g > 1$ then $p_{W_g}(X^g_1, \ldots, X_{n_g}^{g}) \neq p_{\bar\theta_g}(X^g_1, \ldots, X_{n_g}^{g})$; see \cite{TLG24Generic} for more extensive discussion. \cite{TLG24Generic} suggest to use a Beta prior for $W$, and we use the uninformative Beta (uniform) prior if not stated differently.
\paragraph{Universal inference.}
In the given problem, a standard version of the \emph{Universal Inference (UI) e-variable} proposed by \cite{WRB20Universal} with respect to the fixed alternative $\{P_{(\theta_a,\theta_b)}\}$ is given by
\begin{equation*}
	S_{\UI(\theta_a,\theta_b)}= \frac{\theta_a^{Y_a}(1-\theta_a)^{n_a-Y_a} \theta_b^{Y_b}(1-\theta_b)^{n_b-Y_b}}{\widehat{\theta}^{N_1}(1-\widehat{\theta})^{n_a+n_b-Y_a-Y_b}}\,,
\end{equation*}
where $\widehat{\theta}=N_1/n$ denotes the maximum likelihood estimate of the common success probability under the null. For the general alternative $\calQ$ and general prior $W$, we report the mixture e-value $S_{\UI(W)}=\int S_{\UI(\theta_a',\theta_b')} \diff W (\theta_a',\theta_b')$.

While this construction works for general priors that may allow dependence under $W$, the formula simplifies if we again take independent Beta priors, $\theta_a\sim\mathrm{Beta}(\alpha_a,\beta_a)$ and $\theta_b\sim\mathrm{Beta}(\alpha_b,\beta_b)$. The UI e-variable then factorizes as
\begin{equation*}
	S_{\UI(\alpha_a,\beta_a,\alpha_b,\beta_b)} =
	\frac{\mathrm{B}(Y_a+\alpha_a, n_a-Y_a+\beta_a)}{\mathrm{B}(\alpha_a,\beta_a)} \cdot
	\frac{\mathrm{B}(Y_b+\alpha_b, n_b-Y_b+\beta_b)}{\mathrm{B}(\alpha_b,\beta_b)} \cdot
	\frac{1}{\widehat{\theta}^{N_1}(1-\widehat{\theta})^{n_a+n_b-Y_a-Y_b}}\,,
\end{equation*}
where $\mathrm{B}(\cdot,\cdot)$ is the Beta function and we usually take $\alpha_a=\beta_a=\alpha_b=\beta_b=1$ as an uninformative uniform prior.

\paragraph{Conditional e-variables.}
Recently, \cite{GLH+26Optimal} and \cite{HG26Evalues} have introduced \emph{conditional e-values} as an attractive alternative to the theoretically optimal GRO e-value for general exponential families.
Clearly, the hypothesis $\calP$ at \eqref{eq:null-hypothesis} forms a one-dimensional exponential family with parameter $\theta_0$, and the hypothesis $\calQ$ at \eqref{eq:alternative-hypothesis} forms a two-dimensional exponential family with parameters $(\theta_a,\theta_b)$. For the given data,
the summary statistic $N_1=Y_a+Y_b$ is sufficient for $\calP$, and the vector $(N_1,Y_a)$ is sufficient for $\calQ$. Moreover, under the null, $N_1$ is binomially distributed with parameters $n$ and $\theta_0$, and, under the alternative, $Y_g$ is binomially distributed with parameters $n_g$ and $\theta_g$, for $g=a,b$. We denote the probability mass functions of the sufficient statistic $Y_a$ by $f_{Y_a}$, and refer to \cite{Bro86Fundamentals} for an extensive study of exponential families. Next, we will condition on $N_1=n_1$, for some $n_1\leq n_a+n_b$.
It is well-known, and may be verified by standard calculation, that, given $N_1=n_1$, $Y_a$ follows a hypergeometric distribution under the null, that is
\begin{equation*}
	f_{Y_a}(y \mid N_1=n_1)
	=\frac{\binom{n_a}{y}\binom{n_b}{n_1-y}}{\binom{n}{n_1}}, \quad y \in \{\gammamin, \ldots, \gammamax\}\,,
\end{equation*}
for $\gammamin=\max\{0,n_1 - n_b\}$ and $ \gammamax = \min\{n_1, n_a\}$. Crucially, the density $f_{Y_a}(\cdot \mid N_1=n_1)$ is independent of $\theta_0$ by sufficiency. Similarly, for general $(\theta_a,\theta_b)\in \Theta$, $Y_a$, given $N_1=n_1$, follows a \emph{Fisher's noncentral hypergeometric distribution}, that is
\begin{align}\label{eq:fishernon}
	f_{Y_a}(y \mid N_1=n_1)
	= \frac{\binom{n_a}{y}\binom{n_b}{n_1-y} e^{\delta y}}{ \sum_{k=\gammamin}^{\gammamax}\binom{n_a}{k}\binom{n_b}{n_1-k}e^{\delta k}}, \quad y \in \{\gammamin, \ldots, \gammamax\}\,,
\end{align}
where $\delta$ denotes the log odds ratio,
\begin{align}\label{eq:logodds}
	\delta = \log \left(\frac{\theta_a}{1-\theta_a} \cdot \frac{1-\theta_b}{\theta_b}\right) \in \R\,.
\end{align}
Note that the hypergeometric distribution results as a special case for $\delta=0$ which holds if, and only if, $\theta_a=\theta_b$. For fixed $n_a,n_b\geq 1$, $n_1 \leq n_a+n_b$, and $\delta \in {\R}$, we denote the density of Fisher's noncentral hypergeometric distribution with parameters $n_a,n_b,n_1$ and $\delta$, by $f_{\FN(n_a,n_b,n_1,\delta)}$. Since $n_a$ and $n_b$, as well as the number of ones $n_1$ (by conditioning) are assumed to be given, we abbreviate $f_{\FN(n_a,n_b,n_1,\delta)}$ simply by $f_{\FN(\delta)}$ whenever $n_a,n_b$, and $n_1$ are clear from the context. As seen from \eqref{eq:fishernon}, for fixed $n_a,n_b, n_1$, the set of distributions corresponding to $f_{\FN(\delta)}$ themselves constitute a 1-dimensional exponential family with canonical parameter $\delta$. For any $\delta \in \R$, the \emph{conditional e-value} (at log odds ratio $\delta$) is defined as
\begin{equation}\label{eq:def-cond-e-variable}
	S_{\cond(\delta)}(Y_a)
	=\frac{f_{\FN(n_a,n_b,n_1,\delta)}(Y_a)}{f_{\FN(n_a,n_b,n_1,0)}(Y_a)}=\frac{f_{\FN(\delta)}(Y_a)}{f_{\FN(0)}(Y_a)}\,.
\end{equation}
\begin{lemma}
	For any $\delta\in \R$, the conditional e-value $S_{\cond(\delta)}$ at \eqref{eq:def-cond-e-variable} is an e-value for $\calP$.
\end{lemma}
\begin{proof}
	For any $P\in \calP$, $Y_a$, given $N_1=n_1$, is hypergeometrically distributed, and thus
	\begin{align*}
		\E_P[S_{\cond(\delta)}\mid N_1=n_1] = \sum_{y=\gammamin}^{\gammamax}f_{\FN(0)}(y)S_{\cond(\delta)}(y)= \sum_{y=\gammamin}^{\gammamax}f_{\FN(\delta)}(y)=1\,.
	\end{align*}
	The claim follows by the tower property, and the fact that $S_{\cond(\delta)}$ is nonnegative.
\end{proof}
By conditioning, we have reduced the dimensionality of the alternative parameter space, and $S_{\cond(\delta)}$ is an e-value for any $\delta\in \R$. Analogously to the unconditional case, we usually do not know a priori against which particular $\delta$ we should test $\calP$. Thus, we discuss two possible choices in the sequel.

Firstly, given a prior $W$ on $\R$, it is natural to consider the \emph{mixture conditional e-variable}
\begin{equation}\label{eq:def-conditional-e-variable-bayes}
	S_{\cond(W)}(Y_a) = \int S_{\cond(\delta)}(Y_a) \diff W(\delta)\,.
\end{equation}
Note that this e-variable can be thought of as a `conditional' Bayes factor, and as such it has appeared before in the Bayesian literature:
\cite{PP94case} and \cite{DY79Conjugate} give closed form expressions for the conjugate prior on $\delta$ for Fisher's noncentral hypergeometric distribution. Other natural choices for $W$ include Jeffreys' and Gaussian priors; in our experiments we concentrate on the latter.
\begin{remark}[On the computation of the mixture integrals]\label{rem:computation-mixture}
	The mixture integral at \eqref{eq:def-conditional-e-variable-bayes} has no closed form for the Gaussian priors we consider. We thus evaluate the integral by adaptive Gauss--Hermite quadrature. For large tables, the partition function of Fisher's noncentral hypergeometric distribution, which dominates the cost, is evaluated by a saddlepoint approximation. Details are given in Appendices~\ref{app:mix-how} and~\ref{app:normalization-constants}.
\end{remark}

Secondly, since $f_{\FN(\delta)}(\cdot)$ constitutes a 1-dimensional exponential family, we can use a result of \cite{Joh13Uniformly} which states that, for every pre-specified significance level $\alpha\in (0,1)$, among all tests of our usual null $\delta=0$ against the \emph{one-sided} alternative $H_1: \delta > 0$ that take the form $\one\{S_{\cond(\delta)}\geq1/\alpha\}$ for some $\delta\in \R$, the choice $\delta = \delta^+_{\UMP}$ is \emph{uniformly most powerful}, where $\delta^+_{\UMP}> 0$ is given by
\begin{equation}\label{eq:criterion-UMP}
	\KL{f_{\FN(\delta^+_{\UMP})}}{f_{\FN{(0)}}}={\log(1/\alpha)}\,,
\end{equation}
and the results hold as long as $\delta^+_{\UMP}> 0$ satisfying the above display exists; it will then also be unique.
Such a solution exists if and only if the null probability of the most extreme table is strictly smaller than $\alpha$. For example, with $n_a = n_b = 5$, $n_1 = 3, \alpha = 0.05$, the extreme table $y_a = 3$ has null probability $1/12 > 0.05$, so no $\delta$ exists for \eqref{eq:criterion-UMP}: the design is too small to yield level-$0.05$ evidence for $\delta > 0$, whatever the data might be. Then every test of the form $\one\{S_{\cond(\delta)} \geq 1/\alpha\}$ has power zero, and in such a case we set $S_{\cond(\delta^+_{\UMP})} := 1$.
Although no closed-form expression for $\delta^+_{\UMP}$ is available, whenever a solution exists we can find it efficiently by numerical root finding, since the KL divergence in \eqref{eq:criterion-UMP} is strictly increasing for $\delta>0$.
Similarly, if \eqref{eq:criterion-UMP} holds with $\delta^+_{\UMP}$ replaced by some $\delta^-_{\UMP}$, then the test $\one\{S_{\cond(\delta^-_{\UMP})}\geq1/\alpha\}$ is UMP among all tests of the above form against alternative $H_1: \delta < 0$.
If one is interested in a two-sided test, like we are (since we always consider \emph{every} distribution $(\theta_a,\theta_b)\in (0,1)^2$ with $\theta_a \neq \theta_b$ as potential alternative), this suggests to take, in analogy to the standard construction of a two-sided test, the e-variable $S_{\UMP\text{-}2}= (1/2) S_{\cond(\delta^-_{\UMP})}+(1/2) S_{\cond(\delta^+_{\UMP})}$. We call this the \emph{UMP-2} e-variable, even though it formally does not have UMP status any more. UMP-type e-values were used earlier in a $\chi^2$-test setting by \cite{GHK24Authors}.

\section{Comparing e-variables for a single table}\label{sec:oneshot}
Here we provide details underlying the calculations that gave rise to Table~\ref{tab:results-motivation-table-introduction}
and we analyze the dismal behavior of the Turner e-variable on Table~\ref{tab:motivation-table-introduction}.
To start with the latter: if we naively apply the Turner e-variable to the whole table, considered as a single batch, we simply get an e-variable of 1. This is a direct consequence of the fact that the Turner e-variable does not facilitate parameter learning \emph{within} a batch. In the notation of Section~\ref{sec:single-e}, \cite{TLG24Generic} use priors $W_{a}$ and $W_{b}$ that are identical, which implies that we get $\bar\theta= \bar{\theta}_a=\bar{\theta}_b$ for some $\bar\theta$, resulting in a likelihood ratio with the alternative represented by $(\theta_a,\theta_b)=(\bar\theta,\bar\theta)$. The corresponding distribution is an element of the null, making the e-variable equal to 1. This was, in fact, noticed by \cite{TG23Exact}, and for the case of one-shot large tables $B$ they implicitly suggested to decompose the table into \emph{mini-batches}, i.e.\ several small tables $B_1, \ldots, B_t$ whose entries add up to those of $B$. We tried this for a decomposition into (approximately 700) mini-batches with $n_{a,t}=1, n_{b,t}=4$, and that gave rise to the value $4.11$ in Table~\ref{tab:results-motivation-table-introduction}.
In more detail, following the recommendation of \cite{TG23Exact}, we computed Turner's sequential e-variable (see Section~\ref{sec:seq-turner}) on these individual batches (with priors in each batch equal to posteriors for the previous batch), and report their product. This turns out to strongly depend on the particular sample splitting chosen, so to  obtain a stable result we average over 5000  sample splittings (recall that an average of e-variables remains an e-variable).

This mini-batched version of the Turner e-variable does allow for learning; $\bar\theta_a$ and $\bar\theta_b$ are updated, based on the data, from one mini-batch to the next. We identified four potential reasons for why it is still  inferior to the e-variables we discuss next: first, it forces us to throw away data points --- at some point, one of the two groups is `exhausted' and we are left with a remaining batch of data points that all fall in the same group. These data points (252 data points in group $b$, for our table) cannot be used (we also tried batches with $n_{a,t}=1,n_{b,t}=5$ but this forces us to throw away points in group $a$ rather than $b$).
A second potential reason is that, in all reasonable decompositions, $\max\{n_{a,t},n_{b,t}\}>1$, so the data do not come in pairs and hence Turner's e-process does not have the
\emph{$W_{1}$-GRO martingale}
status (see Section~\ref{sec:seq-turner}) under any prior $W_1$ on the alternative.
A third potential reason for the bad behavior is the choice of prior: based on a large sample simulation study, \cite{TLG24Generic} recommend, as a default, the use of a $\mathrm{Beta}(0.18,0.18)$ prior rather than e.g. the  more standard Jeffreys prior or the uniform prior we used for Table~\ref{tab:results-motivation-table-introduction}.
The fourth potential reason is the inherent cost, in terms of (e-) power, of using a prior that is spread out over the entire 2-dimensional parameter space.

To figure out which of these four reasons is the most important, we simulated a balanced table design with $n_a=n_b=700$ and an unbalanced design with $n_a=700$, $n_b=2800$, both with event probabilities $(\theta_a,\theta_b)=(0.22,0.28)$, comparable to those in real data from Table~\ref{tab:motivation-table-introduction}. Each such \emph{one-shot} table is split at random into $700$ tables with the same group-size ratio as the full table ($1{:}1$ and $1{:}4$, respectively), as if they had arrived sequentially, so that every observation is exhausted.
Since there is substantially more signal in the design with $n_a = 700, n_b=2800$ than in $n_a= n_b=700$, which might hinder fair comparison, we also added a third, balanced,  table with $n_a= n_b = 1120$, which, based on the central limit theorem, we might  a priori expect to convey a similar amount of data as the unbalanced table: in a 2-sample z-test, the `effective sample size per group' is given by $2 (n_a n_b)/(n_a+n_b)= 700 \cdot 2800/3500 = 1120$.
For all three tables we compared the e-value obtained with the Turner e-variable with the uniform prior to the one with the  $\mathrm{Beta}(0.18,0.18)$ prior, as well as with all other e-variables of  Table~\ref{tab:results-motivation-table-introduction} and the GRO e-variable for ground truth $(0.22, 0.28)$. We sample $1000$ \emph{one-shot} tables per design, calculate the corresponding e-variables and report their geometric average, to get an estimate of their exponentiated e-power (for the Turner split e-variables we again averaged over $5000$ random splits). The  corresponding e-variables are in Table~\ref{tab:synthetic-tables}, Appendix~\ref{app:table}. The table  shows that, in all three settings, we obtain the same ordering of e-values as in Table~\ref{tab:results-motivation-table-introduction}. Further, Turner with the default prior is clearly outperformed by Turner with the uniform prior. This suggests that the first issue (data trimming) and the second one (asymmetry) have only a minor effect on its performance, and the uniform prior was not such a bad choice: the fourth issue, the inherent costs of using a spread-out prior,  seems to be the main explanation.

We may get some feel for this cost using the asymptotic results of \cite[Theorem 4]{HG26Evalues}. In their language, what we call a `batch' is a single data point; what we call the Turner e-variable is their \emph{sequential-RIPr} e-variable. Part 3 of their result implies the following: suppose we were to pick a prior $W_{\delta}$ that puts all its mass on the 1-dimensional curve of all $(\theta_a,\theta_b)$ that all share the same odds ratio, i.e.\ that satisfy \eqref{eq:logodds} for the same $\delta$, and the data are actually sampled from a fixed `true' $(\theta^*_a,\theta^*_b)$ with log odds ratio $\delta$.

Then the expected e-power (logarithmic growth) difference between the $(\theta^*_a,\theta^*_b)$-GRO e-value (obtainable by an oracle that has access to $(\theta^*_a,\theta^*_b)$) and the  Turner e-variable, for a total of $n$ batches, is of order $c_1 \log n + O(1)$ for a constant $c_1$ close to, but larger than $0$ (see their Equation (4.3) which shows that for $(\theta^*_a,\theta^*_b)$ as in the simulations, and data coming in pairs, we get $c_1=0.0024$).

If we now further put a prior on $\delta$ itself, then the additional cost (for not knowing $\delta$) in terms of expected logarithmic growth is of order $(1/2) \log n + O(1)$; this follows from the classic expansion of the log marginal likelihood for exponential families by \cite{ClarkeB90}; see also \citep{RAG26Optimal}. We thus have a nonnegligible total e-power loss compared to an oracle of order $(1/2 + c_1) \log n + O(1)$; we return to this number further below.

The \emph{UI} e-variable behaves even much worse than the Turner one throughout all tables. This is also consistent with  \cite[Theorem 4]{HG26Evalues}. Part 1 of their theorem implies that
asymptotically, the Turner e-variable, based on prior $W_{\delta}$ for fixed $\delta$, for a total of $n$ batches, has expected growth that is of order $c_2 \log n + O(1)$ larger than that of UI, for $c_2= (1/2- c_1)$ with $c_1$ as above. We would then expect a ratio between both e-variables of about $\exp( (1/2-c_1) \log n + O(1))$. Ignoring the small constant $c_1 \approx 0.0024$, this will be approximately equal to $C_n \sqrt{n}$, where $n$ is the number of batches, which, due to our setting $n_{a,t}=1, n_{b,t}=4$ (see above) was approximately $700$ in the table in the main text and exactly 700 in two of the tables in the appendix (accounting for a factor of $\sqrt{700} \approx 26$), and $C_n$ tends to an unknown positive constant. This asymptotic analysis holds for \emph{every} fixed $\delta$, suggesting that something similar still holds if, as in our implementation of UI and Turner, we use a prior $W$ spread out over all $(\theta_a,\theta_b)$ rather than just those corresponding to a particular $\delta$.

The {\em mixture conditional e-variable\/} performs somewhat, but not much (a factor of approximately 2 in all tables) better than Turner's. Indeed, in terms of asymptotics, it can be shown that the conditional e-variable defined for a fixed $\delta$, if $\delta$ is well-specified, is asymptotically GRO up to a constant, which means its e-power is asymptotically larger than Turner's with prior $W_{\delta}$ by $c_1 \log n + O(1)$. Yet, by putting a prior on $\delta$ we once again lose an additional term of $(1/2) \log n$ \citep{GR19Minimum,GGG26Testing,RAG26Optimal}.
We suspect that the reason it has higher e-power in practice  than Turner's is because of a different $O(1)$ term in the regret rather than the very small $c_1 \log n$ term.

The {\em UMP-2\/} conditional e-variables avoid the $(1/2) \log n$ cost by putting essentially all prior mass on $\delta$'s that would allow us to reject with high probability at the given sample sizes and $\alpha$s, at the price of performing very badly if we were to consider very different $\alpha$s or sample sizes. Since, for the case of a single table, the sample size is fixed, we only need to worry about misspecifying $\alpha$. Note that the  UMP-2 e-variable is still valid for any other significance level $\alpha^* \neq \alpha$, that is, for every $P\in\calP$, $P(S_{\UMP\text{-}2}>1/\alpha^*)\leq \alpha^*$ for \emph{all} $\alpha^* \in (0,1)$: if we take $\alpha^* \neq \alpha$, the test may be suboptimal in terms of power, but still has the Type-I error guarantee $\alpha^*$. We have run additional experiments that show that performance of the UMP-2 e-variable is relatively robust with respect to the choice of this original significance level as long as it lies in some reasonable interval (e.g.\ $[0.01,0.1]$): apparently the price in terms of e-power for a somewhat wrong guess of $\alpha$ is  much smaller than the $(1/2) \log n$ cost incurred by having a prior over $\delta$.

Finally, as to the \emph{p-to-e} calibrators, the underlying p-value, being based on Fisher's exact test, works by conditioning on $n_1$ and modeling $Y_{a}$ as a hypergeometric, just like our conditional e-variables --- in that sense, we would expect somewhat similar behavior. However, the particular choice of calibrators $f$ and $g$ is entirely disconnected from the hypergeometric so in the end we were a bit surprised by the fact that they perform reasonably well. Nevertheless, in all 44 tables supplied by \cite{DSS+12How}, we found that whenever the Fisher exact p-value was smaller than $0.15$, its $f$-calibration performed worse than UMP-2 with $\alpha=0.05$, and whenever it was smaller than $0.07$, its $f$-calibration performed worse than UMP-2 with $\alpha = 0.01$; in other words, when it matters (i.e. when there is any chance to reject at all), UMP-2 outperforms $f$-calibration.

\section{Sequential analysis}\label{sec:seq}
\subsection{Setup and notation}

We now assume that data arrive in batches $(B_t)_{t \in \N}$ over time, and that, at each time point $t\in \N$, we observe batch $B_t$ consisting of $n_{a,t}$ observations in group $a$ and $n_{b,t}$ observations in group $b$. We denote by $Y_{a,t}$ and $Y_{b,t}$ the number of ones at $t\in \N$ in group $a$ and $b$, respectively, and let $n_t=n_{a,t}+n_{b,t}$, and $N_{1,t}=Y_{a,t}+Y_{b,t}$. Similarly, we let $n_g^t=\sum_{\ell=1}^tn_{g,\ell}$, and $Y_{g}^t=\sum_{\ell=1}^t Y_{g,\ell}$, for $g=a,b$, and $n^t=n_{a}^t+n_{b}^t$, and $N_{1}^t=Y_{a}^t+Y_{b}^t$. For $t\in \N$, we summarize the data $B_t$ \emph{at} $t$, and the total data $B^t=(B_1,\ldots,B_t)$ \emph{until and including} $t$ in tables as given in Tables~\ref{tab:data-at-t} and \ref{tab:data-until-t}.

\begin{figure}
	\centering
	\begin{minipage}[t]{0.48\textwidth}
		\centering
		\begin{tabular}{llll}
			\toprule
			outcome & a                  & b \\
			\midrule
			1       & $Y_{a,t}$          & $Y_{b,t}$          & $n_{1,t} $ \\
			0       & $n_{a,t}- Y_{a,t}$ & $n_{b,t}- Y_{b,t}$ & $n_{0,t}$ \\
			        & $n_{a,t}$          & $n_{b,t}$          & $n_t$ \\
			\bottomrule
		\end{tabular}
		\caption{Data $B_t$ \emph{at} $t\in \N$.}
		\label{tab:data-at-t}
	\end{minipage}
	\hfill
	\begin{minipage}[t]{0.48\textwidth}
		\centering
		\begin{tabular}{llll}
			\toprule
			outcome & a                 & b \\
			\midrule
			1       & $Y_{a}^t$         & $Y_{b}^t$         & $n_1^t$ \\
			0       & $n_a^t - Y_{a}^t$ & $n_b^t - Y_{b}^t$ & $n_0^{t}$ \\
			        & $n_a^{t}$         & $n_b^{t}$         & $n^{t}$ \\
			\bottomrule
		\end{tabular}
		\caption{Data $B^t$ \emph{until and including} $t\in \N$.}
		\label{tab:data-until-t}
	\end{minipage}
\end{figure}
Throughout the paper, we consider the natural filtration $(\calF_t)_{t\in\N}$, where $\calF_t=\sigma(B^t)$ for $t\in\N$. It was argued in the introduction that e-values are particularly useful in sequential analysis where we want to combine evidence from different studies (tables, batches) over time. We call a sequence $(S_t)_{t\in\N}$ of e-variables for $\calP$ \emph{sequential}, with respect to the filtration $(\calF_{t})_{t\in\N}$, if $(S_t)_{t\in\N}$ is adapted and, for all $P\in\calP$
\begin{equation}\label{eq:def-sequential-e-values}
	\E_P[S_t\mid\calF_{t-1}]\leq 1,\qquad t\in\N\,.
\end{equation}
Given some sequence of sequential e-values $S_1,S_2,\ldots$, we consider their cumulative products
\begin{equation}\label{eq:def-product-of-sequential-e-values}
	M_t = \prod_{\ell=1}^t S_\ell, \quad t\in \N\,.
\end{equation}
It follows directly that $(M_t)_{t\in \N}$ is an e-process for $\calP$, in particular it is a nonnegative supermartingale under any $P \in \calP$, and that it satisfies thus \emph{Ville's inequality} \citep{Vil39Etude}, claiming that, for any $P\in \calP$,
\begin{equation}\label{eq:ville}
	P(\exists\, t \colon M_t \geq 1/\alpha) \leq \alpha, \qquad \text{for all } \alpha \in (0,1)\,.
\end{equation}
Ville's inequality lays the foundation for safe anytime-valid inference \citep{RGVS23Gametheoretic}. It may be seen as a time-uniform generalization of Markov's inequality, and is stronger than $P(M_t\geq 1/\alpha) \leq \alpha$ for all $t\in \N$, see e.g.\ \cite{HRMS21Timeuniform} for a discussion. Any sequence of sequential e-values thus suggests the natural sequential tests $\Psi_t = \one\{M_t\geq 1/\alpha\}$, $t\in \N$, where we reject the null $\calP$ at level $\alpha\in (0,1)$ as soon as $M_t$ exceeds the threshold $1/\alpha$, and, by \eqref{eq:ville}, one may upper bound the probability of ever doing a Type-I error by $\alpha$.
All e-processes we consider in this text are of form \eqref{eq:def-product-of-sequential-e-values}, and hence may be identified with a sequence of sequential e-variables. Below we discuss these sequential e-variables as they arise in Turner's approach and the conditional approach.

\subsection{Sequential Turner e-variables}\label{sec:seq-turner}
For the simple alternative $(\theta_a,\theta_b)$, the GRO e-variable for each block is given by \eqref{eq:GRO}, which takes the form of a likelihood ratio between the alternative and a particular element of the null. If all blocks have the same group-size ratio $n_{a,\ell}/n_\ell$, the data $B^t$ form a single table with this ratio, so that by \citet[Theorem 1]{TLG24Generic} the GRO e-variable for $B^t$ is the likelihood ratio against the null element $\theta_0$ of \eqref{eq:GRO}, which is then the same for every block. Hence the GRO e-variable for $B^t$ is simply the product of the block-wise e-variables \eqref{eq:GRO}, $M_t = \prod_{\ell=1}^t s(Y_{a,{\ell}},Y_{b,{\ell}})$,
with $s$ given by \eqref{eq:GRO-b}; see \cite{KG22Logoptimal} for the general theory of growth-optimal e-processes. If the group-size ratios vary across blocks, the product is still an e-process, but the null element $\theta_0$ of the pooled table differs from the block-wise ones, and the product is no longer the GRO e-variable for $B^t$.

For the full composite alternative, we may turn the Turner e-variable into a sequence of sequential e-variables as follows: we start with a prior $W_{1}$ for the first batch and calculate $S_{\TUR(W_{1})}(B_1)$. We then, for the $t$-th batch, use the Turner e-variable $S_{\TUR(W_{t})}(B_t)$ for $B_t$ with prior $W_{t}$ set equal to the posterior $W_{1} \mid B^{t-1}$ based on all previously observed data.

We conclude with two properties of this procedure: Firstly, the posterior is updated only upon the arrival of a new batch, precluding any within-batch learning. Consequently, if batch $B_t$ is large, Turner's e-value for that batch is based on a likelihood in which all outcomes within each group are predicted using the same Bernoulli distribution. Specifically, for each $g\in\{a,b\}$, every outcome $x_i^g$ in $B_t$ contributes a factor $p_{\bar\theta_g}(x_i^g)$ to the likelihood, with the same $\bar\theta_g$ throughout the batch, where $\bar\theta_g$ depends only on the outcomes in the preceding batches $B_1,\ldots,B_{t-1}$.
Secondly, if all batches $B_t$ are pairs, $n_{a,t}= n_{b,t}=1$, and the prior $W_{1}$ renders $\theta_a$ and $\theta_b$ independent, then so does, for each $t$, the posterior $W_{t}$ that is used as prior in batch $B_t$. As a result, following the reasoning of the previous section, the $t$-th sequential Turner e-variable $S_{\TUR(W_{t})}$ is the $W_{t}$-GRO e-variable.
Indeed, it follows from \cite[Theorem 2]{TM26Optimal} that the resulting martingale $(M_t)_{t\in \N}$ then has an optimality property under $W_1$ and thus may be called the \emph{$W_{1}$-GRO martingale}: namely, if we take any other supermartingale with starting value $1$, say $(M'_t)_{t\in \N}$, then in expectation under the Bayes marginal $P_{W_1}$, (i.e.\ regarding the prior $W_1$ as `correct'), then under any stopping time $\tau$, the expectation of $\log M_{\tau}$ is at least as large as that of $\log M'_{\tau}$. Additionally, \cite{HG26Evalues} show that, for general exponential families, the growth rate of this sequential version of GRO differs from the `overall' optimal, relative to a fixed $(\theta_a,\theta_b)$ GRO by a mere $c \log n$ for some small ($< 1/2$) positive constant $c$. The upshot is that we may expect good performance if all tables are pairs, but it is not clear whether this carries over to general tables.
\subsection{Sequential conditional e-variables}
A first, standard idea \citep{RGVS23Gametheoretic} is to use \emph{sequential conditional e-values based on plug-in estimators}, i.e.\ defined as
\begin{equation}\label{eq:def-cond-e-variable-sequential}
	S_{\cond(\delta_t)}(B_t)
	=\frac{f_{\FN(n_{a,t},n_{b,t},N_{1,t},\delta_t)}(Y_{a,t})}{f_{\FN(n_{a,t},n_{b,t},N_{1,t},0)}(Y_{a,t})}, \quad t\in \N, \delta_t \in \R\,,
\end{equation}
for some predictable sequence $(\delta_t)_{t\in \N}\subseteq \R$. If we take $\delta_t$ constant for all $t$ and the data come in as pairs (each $B_t$ contains a single outcome in each group), then \eqref{eq:def-cond-e-variable-sequential} generalizes the SPRT for sequential testing of two proportions already used by \cite{Wal47Sequential}. On the other hand, $\delta_t$ may also be estimated (i.e.\ \emph{learned}) based on $B^{t-1}$: the conditional requirement at \eqref{eq:def-sequential-e-values} allows us to adaptively learn the true log odds ratio $\delta$, and thereby to increase power if the alternative is true. This further suggests to consider the \emph{sequential conditional mixture e-values} defined as
\begin{equation}\label{eq:def-conditional-e-variable-bayes-sequential}
	S_{\cond(W_t)}(B_t) = \int S_{\cond(\delta)}(B_t) \diff W_t(\delta)\,,
\end{equation}
for some predictable sequence $(W_t)_{t\in \N}$ of priors over $\R$, where the natural choice is to choose $W_t$ as the Bayesian posterior for $\delta$ after having seen the data $B^{t-1}$. In the following analysis, we refer to the above method of reporting the product of Bayes-updated sequential conditional mixture e-variables as \emph{Bayes Cond-I}. We note that, while the individual e-variables admit a conditional Bayes factor interpretation, the interpretation of their product requires care: with $W_t$ the posterior based on the conditional likelihoods of $B_1,\ldots,B_{t-1}$, the product telescopes to a single mixture, $\prod_{\ell\leq t}S_{\cond(W_\ell)}(B_\ell)=\int\prod_{\ell\leq t}S_{\cond(\delta)}(B_\ell)\diff W(\delta)$ (Appendix~\ref{app:seq-cond-I}), in which every batch is conditioned on its own total $N_{1,\ell}$. This product is therefore not equal to the conditional Bayes factor of the pooled table $B^t$, which conditions once on $N_1^t$; for \emph{unconditional} Bayes factors the two constructions would coincide.

\begin{remark}[On the nomenclature `Cond-I']
	The name `Cond-I' reflects the existence of a second natural construction: Instead of multiplying the sequential conditional mixture e-variables across batches, one may, at each round, merge all data observed so far into a single table and compute the corresponding conditional mixture statistic based on the pooled data. The resulting sequence of statistics is generally not itself an e-process. It can, however, be turned into one by normalizing its increment at each round by its conditional worst-case expectation under the null, an idea inspired by \cite{Dic25Rescaled}.
	We refer to the resulting procedure as \emph{Bayes Cond-II}. Our results indicate that Bayes Cond-II is never clearly better than the better of the Turner e-variable and Bayes Cond-I, clearly worse than Turner's for large effect sizes, clearly worse than Bayes Cond-I if means can change over time, while being computationally considerably more involved. We therefore do not discuss this alternative extensively in the main text. Nevertheless, since it is an intuitively reasonable method with favorable asymptotic properties, one may (as we were) be inclined to think that it might provide the best of both worlds. It is therefore useful to put on record that it does not, so we include it in the subsequent figures. A detailed description and analysis of Bayes Cond-II are provided in Appendix~\ref{app:cond-II}.
\end{remark}

Finally, we note that the UMP based approach presented in Section~\ref{sec:preliminaries} is not well-suited for a sequential application, since the optimal log odds ratio would be computed for each batch independently and there is no learning of the alternative between batches. The resulting e-variables satisfy the sequential validity requirement, but they do not learn from previous batches and are expected to perform worse in the long run than methods that do.

\begin{table}[h]
	\centering
	\begin{tabularx}{\textwidth}{ll}
		\toprule
		\textbf{Notation}                                      & \textbf{Description}                                                          \\
		\midrule
		$B_t$ ($B^t$)                                          & Data entering at (until) time $t$                                             \\
		$n_{a,t},n_{b,t}$ ($n_a^{t},n_b^{t}$)                  & Group sizes at (until) time $t$                                               \\
		$Y_{a,t},Y_{b,t}$ ($Y_a^{t},Y_b^{t}$)                  & Total number of ones in group $a$ and $b$ at (until) time $t$                 \\
		$N_{1,t}$ ($N_1^{t}$)                                  & Total number of ones in both groups at (until) time $t$                       \\
		$S_{\GRO(\theta_a,\theta_b)}(B_t)$ ($S_{\GRO(\theta_a,\theta_b)}(B^t)$)                          & GRO e-variable for $B_t$ ($B^t$) w.r.t.\ $Q=\{P_{(\theta_a,\theta_b)}\}$                       \\
		$S_{\TUR(W)}(B_t)$ ($S_{\TUR(W)}(B^t)$)                                         & Turner e-variable for $B_t$ ($B^t$) with prior $W$                                              \\
		$S_{\cond(\delta)}(B_t)$ ($S_{\cond(\delta)}(B^t)$)             & Conditional e-value for $B_t$ ($B^t$) at $\delta$  \\
		$S_{\cond(W)}(B_t)$ ($S_{\cond(W)}(B^t)$)                    & Conditional e-value for $B_t$ ($B^t$) with prior $W$  \\
		$S'_{\cond(\delta)}(B^t)$ ($S'_{\cond(W)}(B^t)$)             & Cond-II e-value at $\delta$ (with prior $W$)          \\
		\bottomrule
	\end{tabularx}
	\caption{Notation overview for the sequential setting.}
	\label{tab:notations}
\end{table}

\section{Comparison of Turner's and conditional e-variables in sequential settings with fixed means}\label{sec:comparison}
\subsection{Simulation setting}
We consider independently distributed data streams for group $a$ and $b$, according to two Bernoulli processes with \emph{fixed means}, i.e.\ fixed oracle parameters $\theta_a$ and $\theta_b$, respectively. We evaluate the performance of various sequential e-variables $S_t$ by simulation. We present three figures, Figure~\ref{fig:gain} in this section and Figures~\ref{fig:evidence}--\ref{fig:stoppingtime} (collected in Appendix~\ref{app:figures}), each of which contains 24 panels corresponding to 24 simulations that differ in the data generating $(\theta_a,\theta_b)$, the sizes $n_a+n_b$ and ratio $n_a/n_b$ of each batch (where for simplicity we assume that the batches arriving in each simulation all have the same size and ratio), i.e.\ for each batch $B_t$, we have $n_{a,t}= n_a, n_{b,t}= n_b$ for some fixed $n_a, n_b$.

\begin{figure}[hbt]
	\centering
	\includegraphics{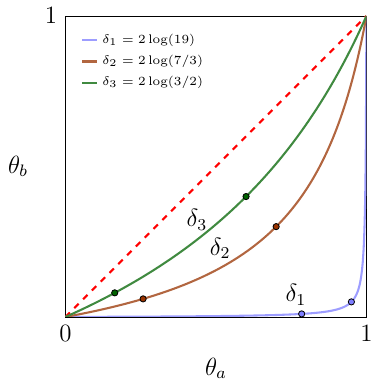}
	\caption{Simulation parameters. The three curves correspond to the specified log odds ratios; the dots mark the six initial configurations $(\theta_a,\theta_b)$, with two for each $\delta$: one on the off-diagonal and one near the corner.}
	\label{fig:visualize-param}
\end{figure}

We consider three configurations of the \emph{effect size} $\delta$ for the data-generating distribution: $\delta=2\log 19$ (very large effect, making rejection of the null easy; first two rows of the figures), $\delta=2\log(7/3)$ (moderate effect, for which rejection is still relatively easy; third and fourth rows), and $\delta=2\log(3/2)$ (small-to-moderate effect, making rejection more difficult; fifth and sixth rows), which correspond to different distances from the null, the diagonal of the parameter space in Figure~\ref{fig:visualize-param}.
For each of these effect sizes, we chose two concrete instantiations indicated by two dots in Figure~\ref{fig:visualize-param}: one on the counterdiagonal, namely $(\theta_a,\theta_b)=(0.95,0.05)$ (first row), $(\theta_a,\theta_b)=(0.7,0.3)$ (third row), and $(\theta_a,\theta_b)=(0.6,0.4)$ (fifth row); and one closer to the corner, namely $(\theta_a,\theta_b)=(0.78,0.01)$ (second row), $(\theta_a,\theta_b)=(0.26,0.06)$ (fourth row), and $(\theta_a,\theta_b)=(0.16,0.08)$ (sixth row), respectively, where the specific values towards the corner are obtained by dividing $\theta_b$ on the counterdiagonal by $5$ and picking $\theta_a$ accordingly keeping $\delta$ fixed.

Each of these six configurations is combined with four batch sizes: balanced batches $(n_a,n_b)=(5,5)$ and $(50,50)$ (first and third columns of the figures) and unbalanced batches $(20,5)$ and $(200,50)$ with group-size ratio four (second and fourth columns).

Figure~\ref{fig:gain} measures the deviation from the $(\theta_a,\theta_b)$-GRO e-variable.
This metric is defined
as the expected difference,
\begin{equation}\label{eq:relgrowth}
	\E_{P_{(\theta_a,\theta_b)}}
	\left[ \log \prod_{\ell=1}^t s_{\GRO(\theta_a,\theta_b)}(Y_{a,\ell},Y_{b,\ell}) -\log\prod_{\ell=1}^t S_\ell\right] = \E_{P_{(\theta_a,\theta_b)}}
	\left[ \sum_{\ell=1}^t \log \frac{s_{\GRO(\theta_a,\theta_b)}(Y_{a,\ell},Y_{b,\ell})}{S_\ell}\right]\,,
\end{equation}
with the explicit formula for the GRO given by \eqref{eq:GRO} and \eqref{eq:GRO-b}, and where $S_\ell$ denote the sequential e-values of interest. We desire
$S_{\ell}$ for which \eqref{eq:relgrowth} is small no matter what $(\theta_a,\theta_b) \in (0,1)^2$ are --- a criterion which is known as \emph{REGROW} (RElative (with respect to an oracle with access to $(\theta_a,\theta_b)$) GROwth in the Worst case) \citep{GHK24Safe}.
Figure~\ref{fig:gain} provides a comparison for $S_\ell$ being either the sequential Turner e-variable $S_{\TUR(W_{\ell})}(B_\ell)$, the Bayes Cond-I e-variable $S_{\cond(W_\ell)}(B_\ell)$, or the Bayes Cond-II e-variable $S'_{\cond(W)}(B^\ell)$. The latter two are additionally compared with their oracle counterparts $S_{\cond(\delta)}(B_\ell)$ and $S'_{\cond(\delta)}(B^\ell)$, respectively, evaluated at the true value of $\delta$. As discussed in Section~\ref{sec:oneshot}, $S_{\UMP\text{-}2}$ performs best by far in the one-table scenario, whereas, at the other extreme, the Turner e-variable is trivial for the first batch. Therefore, and to make the comparison between the conditional and Turner e-variables fairer, we set $S_1=S_{\UMP\text{-}2}(B_1)$ throughout all configurations; note though that the prior $W_2$ on $(\theta_a,\theta_b)$ used by $S_{\TUR(W_{2})}$ is set to the posterior obtained from the original prior $W_1$ and the first batch $B_1$; similarly for the prior $W_2$ on $\delta$ used by $S_{\cond(W_2)}(B_2)$.
\begin{figure}[p]
	\centering
	\thisfloatpagestyle{empty}
	\includegraphics{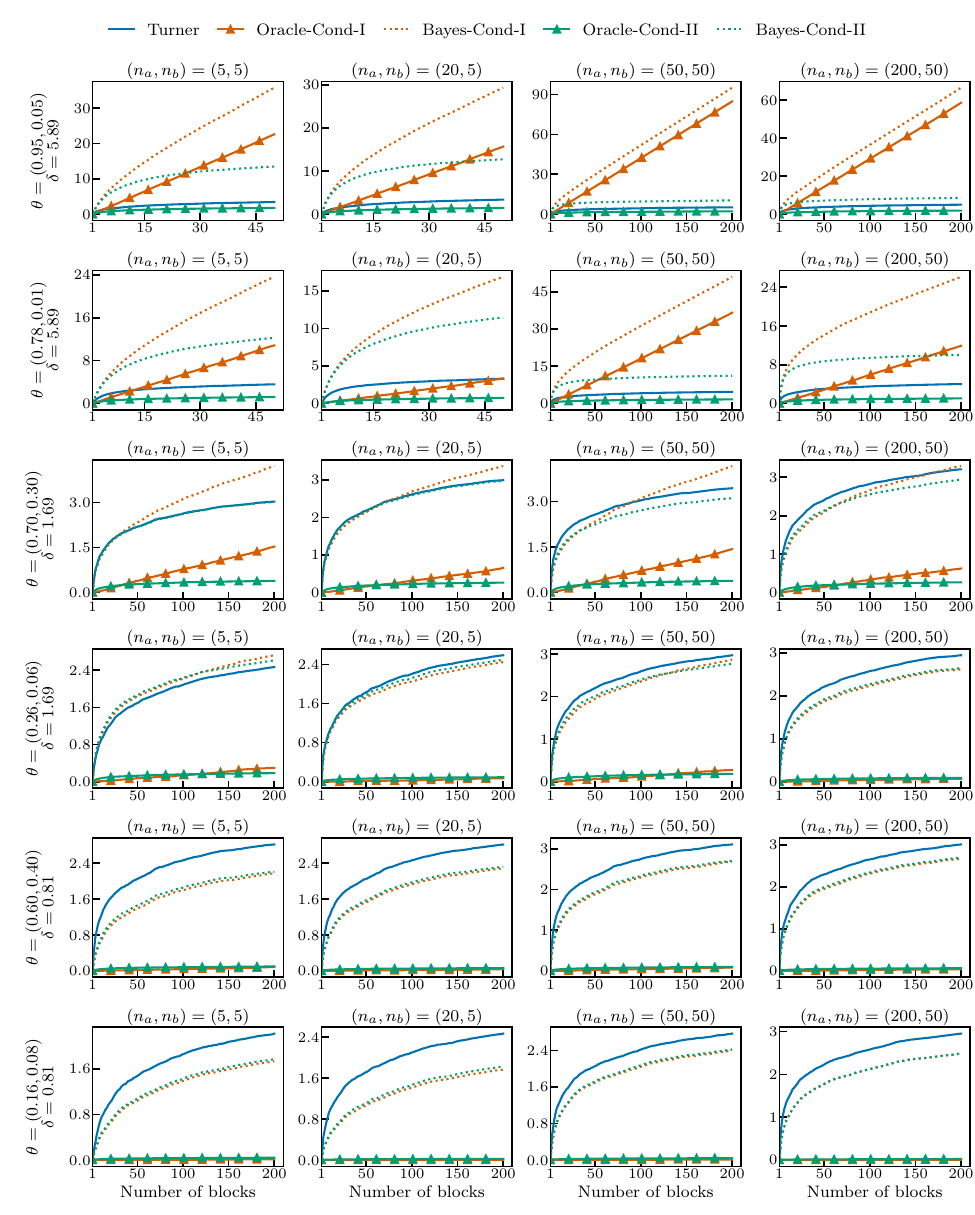}
	\caption[Loss in e-power relative to GRO]{Empirical expected (log) loss of E-power of sequential Turner (blue), Cond-I (orange), Cond-II (green) compared to GRO as given in \eqref{eq:relgrowth}; lower is better. Oracle methods use the true value of $\delta$ and are shown as solid lines with triangular markers. Bayes variants are drawn as dotted lines and start from a standard Gaussian distribution. Every method uses the UMP e-value on the first block for fair comparison. Loss is plotted against the number of observed blocks, averaged over $1000$ simulated runs. Columns vary the group sizes $(n_a, n_b)$; rows vary the means $\theta = (\theta_a, \theta_b)$.}
	\label{fig:gain}
\end{figure}
We provide two additional simulations for the same 24 experimental settings; since these simply confirm the conclusions of Figure~\ref{fig:gain}, to save space we relegate the corresponding Figures~\ref{fig:evidence} and~\ref{fig:stoppingtime} to Appendix~\ref{app:figures}.

First, Figure~\ref{fig:evidence} reports the expected accumulated evidence over time as a measure of performance. It depicts the averaged log cumulative products of the sequential Turner and sequential conditional e-values with increasing number of batches. Rejection at level $\alpha=0.01$ corresponds to an accumulated log-evidence of $\log(100)\approx 4.60$, and intuitively we expect to reject the null after roughly the number of batches at which the expected evidence crosses this threshold. However, since this reasoning can be misleading in general, we report also the stopping time distribution as a third measure of performance: In Figure~\ref{fig:stoppingtime}, we next compare the stopping times $\tau = \min\left\{t\geq 1 \hspace{0.1cm}\mid\hspace{0.1cm} \prod_{\ell=1}^t S_\ell \geq {1}/{\alpha}\right\}$ at level $\alpha=0.01$
for the sequential Turner and sequential conditional e-values. All plots are generated by averaging over $N=1000$ runs of each simulation.

\subsection{Results}
Other than for the first table, the prior on $(\theta_a,\theta_b)$ in the Turner e-variable and on $\delta$ in the Bayes-Cond e-variables, being a posterior based on previous tables, is informative from the second table onwards, and the performance of all three e-processes is now satisfyingly strong after all.
For the Turner e-variable, the loss in Figure~\ref{fig:gain} flattens out after the first batches --- quickly for the large effect sizes in the first two rows, more gradually for the smaller ones. As explained in Section~\ref{sec:seq}, the plug-in parameters $(\bar\theta_a,\bar\theta_b)$ are only updated between batches; as they converge to $(\theta_a,\theta_b)$, the loss per batch vanishes and the accumulated loss grows only logarithmically. For Bayes Cond-I, in contrast, the loss grows linearly and, for the large effect sizes, exceeds Turner's by a wide margin after a handful of batches. The oracle version $S_{\cond(\delta)}(B_t)$ (orange triangles) reveals why: even with the true $\delta$, the conditional e-variable is a fixed amount worse than $S_{\GRO(\theta_a,\theta_b)}$ on every batch --- an amount that stays bounded as the batch size grows \citep{HG26Evalues}, but accumulates linearly over batches of fixed size. The remaining gap to Bayes Cond-I is the price for learning $\delta$, inflated in the first two rows by the standard Gaussian prior centered far from $\delta\approx 5.9$.

Since a linear loss must eventually exceed a logarithmic one, the Turner e-variable should overtake Bayes Cond-I in every configuration. For the moderate effect size, this happens within the horizon of the figure for $(\theta_a,\theta_b)=(0.7,0.3)$ (third row), but not yet for $(0.26,0.06)$ (fourth row), where Bayes Cond-I stays slightly below Turner; for the small effect size (last two rows), Bayes Cond-I is ahead by roughly $0.3$--$0.6$ for most of the evaluation period, and the crossing point lies far beyond the horizon of the figure --- long after the null has typically been rejected. This slight edge over Turner can be explained by the fact that the Turner e-variable does not learn (i.e.\ there is no updating of $(\bar\theta_a,\bar\theta_b)$) within each batch, and, relatedly, as stated in Section~\ref{sec:seq-turner}, does not have GRO status under any prior since the tables are not simply pairs. Bayes Cond-II, which pools all data before conditioning, avoids the linear term, but is clearly worse than Turner for the strong effect sizes and at best marginally better than the other two otherwise; we defer its discussion to Appendix~\ref{app:cond-II}.

Figures~\ref{fig:evidence} and~\ref{fig:stoppingtime} put these differences into perspective. In terms of accumulated evidence, the curves are indistinguishable in most panels, and the differences of Figure~\ref{fig:gain} are apparent only for the small batches in the first two columns. What is often most relevant in practice is how these quantities compare to the threshold $\log(1/\alpha)\approx 4.6$ for $\alpha=0.01$: for $(\theta_a,\theta_b)=(0.95,0.05)$, a single batch of size $(5,5)$ yields about $5$ in expected log-evidence, so that a loss of a few units is negligible, whereas for $(\theta_a,\theta_b)=(0.16,0.08)$ it yields less than $0.1$, so that even a difference of half a unit between the methods, as observed in Figure~\ref{fig:gain}, translates into several batches. Accordingly, for the strong effect sizes virtually all runs stop within the first four batches, with Turner visibly faster only for $(\theta_a,\theta_b)=(0.78,0.01)$ with $(n_a,n_b)=(5,5)$; for the moderate effect sizes the stopping time distributions essentially coincide; and for the small ones the conditional methods have a slight edge, their empirical distribution function lying up to about ten percentage points above Turner's at intermediate times, i.e.\ they reject a few batches earlier --- most noticeably for small batches and not at all for the largest ones.

\paragraph{Recommendation.} For fixed means, we thus recommend always handling the first batch with the UMP-2 e-variable of Section~\ref{sec:oneshot}. For the subsequent batches, the Turner e-variable and Bayes Cond-I behave so similarly in all practically relevant regimes that one is essentially free to choose: Turner is never substantially worse, and Bayes Cond-I is slightly ahead only for the smaller effect sizes. Two considerations tip the balance in favor of Turner: Firstly, it is available in closed form (with conjugate Beta priors, $\bar\theta_a$ and $\bar\theta_b$ are simply posterior means), whereas Bayes Cond-I requires a numerical integration over $\delta$ at every batch (Appendix~\ref{app:seq-cond-I}); and secondly, its loss grows only logarithmically, making it asymptotically superior in every configuration. We therefore propose sequential Turner as the default for fixed means; if the means may change at a fixed odds ratio, the picture changes substantially, as we show next.

\section{Changing means}\label{sec:changing-means}
\subsection{Setting}
There are important situations of interest where $\theta_a$ and $\theta_b$ may change between sub-studies or over time while the assumption of a globally fixed odds ratio still is reasonable. Consider, for example, a multi-center clinical trial where baseline event rates vary across hospitals while the treatment odds ratio is assumed constant, or a vaccine trial during a pandemic in which event probabilities may change over time but are assumed to remain at a fixed log odds ratio between the vaccinated and unvaccinated groups. Similar situations arise in online A/B testing, where baseline click or conversion rates may vary substantially over time --- for instance, due to increased shopping activity during the holiday season --- while the relative treatment effect may remain stable.

Both Turner's and the conditional methods remain valid e-processes under such changes. Yet, in this section, we show that conditional e-variables are robust to such changes (i.e.\ their e-power remains mostly unchanged), since, by conditioning, they depend only on the single parameter $\delta$. For the
special case of tables consisting of pairs, one outcome in each group, and a fixed effect size, the corresponding martingale corresponds to Wald's sequential probability ratio test for two proportions, and its robustness to changes of the mean was already noted by \cite{Sie85Sequential}. In contrast, the Turner e-variable is much more sensitive to such changes (its e-power diminishes), as it is parametrized directly by the underlying $\theta_a$ and $\theta_b$.
To demonstrate this, we relax the model assumptions of Section~\ref{sec:model} by allowing the means $\theta_{g,t}$ in groups $g\in\{a,b\}$ to vary across batches $t\geq 1$, while assuming that the log odds ratio remains fixed. That is, we assume that there exists a $\delta\in \R$, such that for all $t$,
\begin{equation*}\label{eq:bernoulli-data-streams-changing-means}
	X_{1,t}^a,X_{2,t}^a,\ldots, X_{n_{a,t},t}^a \iid \mathrm{Ber}({\theta_{a,t}}) \quad \text{and} \quad
	X_{1,t}^b,X_{2,t}^b,\ldots, X_{n_{b,t},t}^b \iid \mathrm{Ber}({\theta_{b,t}})\,,
\end{equation*}
and
\begin{equation*}
	\log \left(\frac{\theta_{a,t}}{1-\theta_{a,t}} \cdot \frac{1-\theta_{b,t}}{\theta_{b,t}}\right)=\delta\,.
\end{equation*}
We call $t\geq 2$ a \emph{change point} if the means change at $t$, i.e.\ if $(\theta_{a,t},\theta_{b,t})\neq(\theta_{a,t-1},\theta_{b,t-1})$; within each batch, the outcomes in each group remain i.i.d.\ Bernoulli. We are not concerned with change point analysis, which is a research area of its own; we only study the robustness of the conditional e-variables to changes of the means between batches.

\subsection{Simulations}
\begin{figure}[hbt]
	\centering
	\begin{subfigure}[t]{0.48\linewidth}
		\centering
		\includegraphics[width=2.7in]{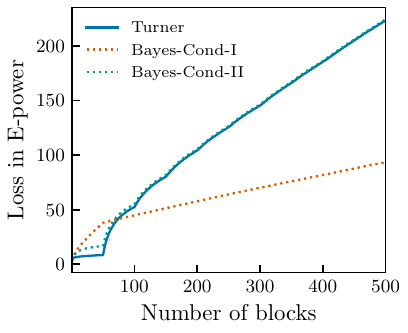}
		\caption{$\delta=2\log(19)$, $10$ equidistant change points.}
	\end{subfigure}
	\hfill
	\begin{subfigure}[t]{0.48\linewidth}
		\centering
		\includegraphics[width=2.7in]{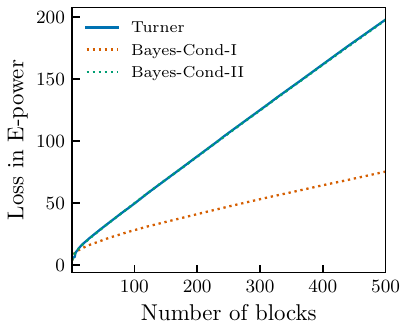}
		\caption{$\delta=2\log(19)$, $100$ equidistant change points.}
	\end{subfigure}
	\caption{Loss in E-power relative to the oracle $S_{\GRO}$, for fixed group sizes $(n_a,n_b)=(5,5)$. Each line shows the average over $1000$ independent replications. In each setting, the data-generating parameters $(\theta_a,\theta_b)$ change at equally spaced change points while the log odds ratio remains fixed. At each change point, a new value of $\theta_a$ is drawn from a uniform distribution, and the corresponding $\theta_b$ is determined by the fixed log odds ratio.}
	\label{fig:changing-mean}
\end{figure}

We illustrate by simulation that conditional e-variables are substantially more robust to changing means than the Turner e-variable. Since the results are highly conclusive and uniform across different configurations, we report only a small simulation study to keep the exposition concise.
Figure~\ref{fig:changing-mean} compares the deviation from GRO of Turner's and the conditional e-variables when the underlying means vary across batches: For $\delta=2 \log (19)$, the initial pair $(\theta_a,\theta_b)$ is chosen on the counterdiagonal. At equidistant change points, occurring every 50 or 5 batches, a new value of $\theta_a$ is drawn from $\mathrm{Uniform}(0,1)$, and the corresponding value of $\theta_b$ is then chosen so as to preserve the fixed effect size $\delta$. In Appendix~\ref{app:figures}, Figure~\ref{fig:changing-mean2}, we show the analogous graphs for the moderate and small effect sizes considered in the previous section; these show exactly the same trend as Figure~\ref{fig:changing-mean}.

We see a clear and consistent pattern across all configurations: Turner's method accumulates loss at a significantly faster rate than for the fixed mean case, whereas the loss of the Bayes Cond-I approach increases at the same slow rate as in the fixed mean case. The reason, already indicated above, is that Turner's method learns the underlying success probabilities directly rather than the effect size $\delta$, and is therefore not robust to such changes
(we briefly explain why Bayes Cond-II incurs substantial loss as well in Appendix~\ref{app:cond-II}).
In these scenarios, we thus recommend Bayes Cond-I as the default method.

\section{Case study}\label{sec:case-study}

\subsection{The data}
We illustrate the sequential setting using data from the Many Labs 2 meta-analysis \citep{KVH+18Many}, which replicated 28 published psychological studies. Four of these replication studies involve Fisher's exact tests and can be represented by $2\times2$ contingency tables. Here, we focus on the replication of the findings reported by \cite{HCY+07dissociation}.
Whereas the simulations in the previous two sections relied on repeating tables with identical designs $(n_{a,t}= n_{a,t'}, n_{b,t}= n_{b,t'}$ for all $t,t'\in\N$), this is not the case for the real-world studies we consider now, where the ratio $n_{a}/n_{b}$ is different for each study, as shown in the table below. As will be seen, this varying design has no impact on our methods.

The principle of double effect holds that harming others is judged more permissible when the harm is a foreseen side effect rather than the means to achieving a greater good. \cite{HCY+07dissociation} study this principle using variants of the well-known Trolley dilemma. In a first scenario (Trolley 1), participants judged whether it is permissible $(Y=1)$ or impermissible $(Y=0)$ to sacrifice one person to save five others, either by diverting the train (group $a$) or by pushing a large man onto the tracks (group $b$). In a second comparison (Trolley 2), throwing a switch causes the train to strike a man either directly (group $a$) or indirectly via a heavy object (group $b$). We refer to the Appendix of \cite{HCY+07dissociation} for the exact wording and to their Figure~1 for an illustration; their Scenarios 1--2 correspond to Trolley 1 in Many Labs 2, and Scenarios 3--4 to Trolley 2.
Many Labs 2 replicated these comparisons in 74 and 61 follow-up studies, respectively.
The data are summarized in Table~\ref{tab:data-case-study}.
\begin{table}[h]
	\centering
	\begin{tabular}{lSSS}
		\toprule
		{Analysis}                       & {Sample size} & {$\widehat{\delta}$} &{Range of $n_a/n_b$} \\
		\midrule
		\textbf{Trolley 1} (original)    & 2646          & 4.53                 & \\
		\textbf{Trolley 1} (Many Labs 2) & 6842          & 2.44                 & {$0.63-1.9$}\\
		\textbf{Trolley 2} (original)    & 2612          & 0.61                 & \\
		\textbf{Trolley 2} (Many Labs 2) & 7923          & 0.45                 & {$0.62-1.5$} \\
		\bottomrule
	\end{tabular}
	\caption{Summary of the original study and the Many Labs 2 replication. The estimated effect sizes $\widehat{\delta}$ are obtained from the conditional likelihood underlying Fisher's exact test. For the Many Labs 2 data, the sample sizes are the total numbers of observations aggregated across all participating sites.}
	\label{tab:data-case-study}
\end{table}
Importantly, \cite{KVH+18Many} do not report timestamps for the individual follow-up studies, so we do not know the order in which the participating sites collected and reported their data. In the analysis below, we therefore ask the hypothetical question of how many follow-up studies would have been required to replicate the original findings had the Many Labs 2 project used e-values, under the idealized assumption that the sites conducted their studies sequentially.
To account for the arbitrary ordering of the sites, we also consider the accumulated evidence under the worst-case permutation.

\subsection{Method and results}
Based on the conclusions from the previous section, we analyze the data as follows. For the first batch, we compute the UMP-2 e-value and subsequently combine evidence across batches using the Bayes Cond-I approach, since it is plausible that the underlying baseline probabilities vary across studies conducted at different sites and in different cultural contexts. We take a standard Gaussian prior on $\delta$, and use a stringent significance level of $\alpha=10^{-4}$ throughout the meta-analysis, since the large amount of available data allows us to require particularly strong evidence against the null.

\begin{figure}[htbp]
	\centering
	\begin{subfigure}[b]{0.48\textwidth}
		\centering
		\includegraphics{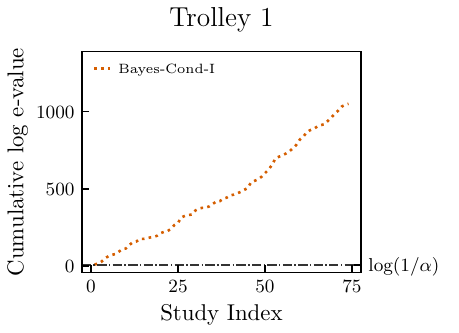}
		\caption{Trolley 1}
	\end{subfigure}
	\hfill
	\begin{subfigure}[b]{0.48\textwidth}
		\centering
		\includegraphics{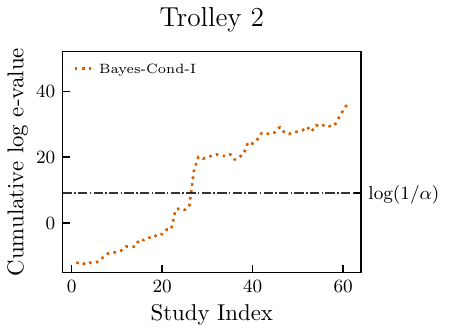}
		\caption{Trolley 2}
	\end{subfigure}
	\caption{Cumulative log-evidence as a function of the number of follow-up studies, ordered alphabetically. The horizontal line indicates the rejection threshold $\log (1/\alpha)$ for $\alpha=10^{-4}$.}
	\label{fig:trolley-results}
\end{figure}

Figure~\ref{fig:trolley-results} shows the accumulated evidence across follow-up studies in alphabetical order. For Trolley 1, the threshold is crossed after only a few follow-up studies, and the final log e-value exceeds $1000$. This strong evidence is perhaps unsurprising given the very large effect size estimated in the original study, $\widehat{\delta}=4.53$, together with the substantial amount of replication data. For Trolley 2, the original finding is also clearly replicated, although the evidence accumulates more slowly and the threshold is crossed only after about 23 follow-up studies.

\begin{figure}[htbp]
	\centering
	\begin{subfigure}[b]{0.48\textwidth}
		\centering
		\includegraphics{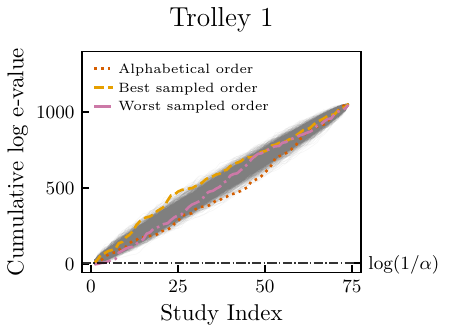}
		\caption{Trolley 1}
	\end{subfigure}
	\hfill
	\begin{subfigure}[b]{0.48\textwidth}
		\centering
		\includegraphics{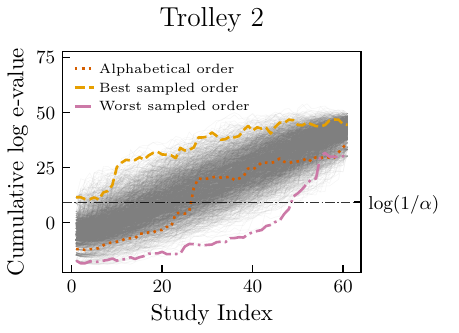}
		\caption{Trolley 2}
	\end{subfigure}
	\caption{Trajectories of the log-evidence of Bayes-Cond-I for 2000 random permutations of the site ordering (gray). The red dotted line is the alphabetical ordering used in the main figure. The orange dashed and purple dash-dotted lines indicate the post hoc best- and worst-case sampled orderings, respectively; the horizontal line marks the rejection threshold $\log (1/\alpha)$ for $\alpha=10^{-4}$.}
	\label{fig:permutations-trolley}
\end{figure}

To account for variability due to the ad hoc ordering of sites, Figure~\ref{fig:permutations-trolley} also reports results for 2000 permutations of the site order, together with the post hoc best- and worst-case trajectories. Here, the best- and worst-case trajectories correspond to the site orderings that minimize and maximize, respectively, the number of sites required for the e-process to cross the threshold $1/\alpha$. Whereas the picture for Trolley 1 remains essentially unchanged, the number of follow-up studies required to reach the desired evidential threshold is much more variable for Trolley 2, ranging from only a few to roughly 50 replication studies.

Overall, these results illustrate the potential efficiency gains from using e-values in pure replication projects: continuous monitoring of the accumulating evidence could, in this example, have led to substantially earlier stopping and thereby reduced the required time, cost, and sample size. In hindsight, the final sample sizes of roughly 7000 and 8000 participants, respectively, appear substantially larger than what would have been needed to establish strong evidence for replication. {We hasten to add though that pure replication was not the main focus of \cite{KVH+18Many}; their broader scientific purposes were estimating effects and variation across sites, for which our analysis does not say much. We still use their data sets simply because they provide a rare example of studies for which many replication studies are available. }

\section{Conclusion}\label{sec:conclusion}
This paper studied e-values and e-processes for testing association in $2\times2$ contingency tables. For a single table, the Turner e-variable performs badly; universal inference is weaker still; and calibrated p-values provide a reasonable but `blind' benchmark; conditional mixture e-variables are still rather weak, and the two-sided UMP e-variable outperforms them all on tables that carry evidence against the null. For sequentially arriving batches, the UMP-2 e-variable should be used for the first batch, after which one has to choose between two methods that learn from the past. Here our simulations show that the Turner e-variable and Bayes Cond-I are practically interchangeable as long as the success probabilities are fixed over time: within the number of batches needed to reject, neither is substantially better, with a slight edge for the conditional approach at small effect sizes. The two differ in their asymptotics --- the loss of the Turner e-variable relative to the oracle grows logarithmically in the number of batches, that of the conditional approach linearly, though at a rate that is negligible for small effects --- and in their computational cost, and both considerations favor the Turner e-variable as the default. A more decisive difference appears when the success probabilities drift over time at a fixed odds ratio: Bayes Cond-I is unaffected, whereas the Turner e-variable can lose a large part of its power. Our recommendation is therefore UMP-2 on the first batch, followed by the Turner e-variable if the means can be assumed fixed and by Bayes Cond-I otherwise. The Many Labs 2 case study illustrates how monitoring the accumulated evidence with sequential e-values could have led to considerably earlier stopping in this replication project.

All our experimental results and subsequent recommendations are for the case that no minimum clinically relevant effect size $\delta$ can be stated in advance. Nevertheless,
in Appendix~\ref{app:minimal-effect-size} we show that our methods are easily adjusted to `separated' alternatives, with minimal effect sizes. Still, we provide no experiments for these and it may be that such experiments would lead to recommendations of different e-processes --- sorting this out would be an interesting task for future work.

\section*{Acknowledgments and AI disclaimer}
We would like to thank Rianne de Heide and Wouter Koolen for most useful discussions in the initial stage of this project, Dante de Roos for suggesting the changing-mean setting, and Alexander Ly for alerting us to and helping us with the ManyLabs 2 data. Yongqi Wang, Sebastian Arnold and (partially) Peter Gr{\"u}nwald were funded by the European Union via ERC Advanced Project 101142168 FLEX. GPT6 was used for some text polishing and for advice in how to efficiently compute the conditional mixture e-processes, and generated part of the text of the corresponding Appendices~\ref{app:mix-how} and~\ref{app:normalization-constants}.
\bibliographystyle{abbrvnat}
\bibliography{biblio}

@book{Bro86Fundamentals,
  title = {Fundamentals of Statistical Exponential Families with Applications in Statistical Decision Theory},
  author = {Brown, Lawrence D.},
  year = 1986,
  series = {Lecture {{Notes}}--{{Monograph Series}}},
  volume = {9},
  publisher = {Institute of Mathematical Statistics},
  address = {Hayward, CA}
}

@article{DY79Conjugate,
  title = {Conjugate Priors for Exponential Families},
  author = {Diaconis, Persi and Ylvisaker, Donald},
  year = 1979,
  journal = {The Annals of Statistics},
  volume = {7},
  number = {2},
  pages = {269--281}
}

@article{Dic25Rescaled,
  title = {Rescaled {{Bayes}} Factors: {{A}} Class of e-Variables},
  author = {Dickhaus, Thorsten},
  year = 2025,
  journal = {Statistics \& Probability Letters},
  volume = {226},
  pages = {110511}
}

@article{DSS+12How,
  title = {How to Analyze Many Contingency Tables Simultaneously in Genetic Association Studies},
  author = {Dickhaus, Thorsten and Stra{\ss}burger, Klaus and Schunk, Daniel and {Morcillo-Su{\'a}rez}, Carlos and Illig, Thomas and Navarro, Arcadi},
  year = 2012,
  journal = {Statistical Applications in Genetics and Molecular Biology},
  volume = {11},
  number = {4}
}

@article{GGG26Testing,
  title = {Testing Maximum Entropy Models with $e$-Values},
  author = {Giuffrida, Francesca and Garlaschelli, Diego and Gr{\"u}nwald, Peter},
  year = 2026,
  journal = {Physical Review E},
  volume = {113},
  number = {5},
  pages = {054306}
}

@article{ClarkeB90,
  author = 	 {B.S. Clarke and A.R. Barron},
  title = 	 {Information-Theoretic Asymptotics of {B}ayes Methods},
  journal = 	 {IEEE Transactions on Information Theory},
  year = 	 1990,
  volume =	 {IT-36},
  number =	 3,
  pages =	 {453-471}
}

@article{GHK24Authors,
  title = {Authors' Reply to the Discussion of `{{Safe}} Testing'},
  author = {Gr{\"u}nwald, Peter and {\noopsort{heide}}{de Heide}, Rianne and Koolen, Wouter},
  year = 2024,
  journal = {Journal of the Royal Statistical Society Series B: Statistical Methodology},
  volume = {86},
  number = {5},
  pages = {1163--1171}
}

@article{GHK24Safe,
  title = {Safe Testing},
  author = {Gr{\"u}nwald, Peter and {\noopsort{heide}}{de Heide}, Rianne and Koolen, Wouter},
  year = 2024,
  journal = {Journal of the Royal Statistical Society Series B: Statistical Methodology},
  volume = {86},
  number = {5},
  pages = {1091--1128},
}

@incollection{GLH+26Optimal,
  title = {Optimal {{E-Values}} for Exponential Families: The Simple Case},
  booktitle = {Information {{Theory}}, {{Probability}} and {{Statistical Learning}}: {{A Festschrift}} in {{Honor}} of {{Andrew Barron}}},
  author = {Gr{\"u}nwald, Peter and Lardy, Tyron and Hao, Yunda and {Bar-Lev}, Shaul K. and {\noopsort{jong}}{de Jong}, Martijn},
  editor = {Klusowski, Jason and Kontoyiannis, Ioannis and Rush, Cynthia},
  year = 2026,
  publisher = {Springer}
}

@article{GR19Minimum,
  title = {Minimum Description Length Revisited},
  author = {Gr{\"u}nwald, Peter and Roos, Teemu},
  year = 2019,
  journal = {International Journal of Mathematics for Industry},
  volume = {11},
  number = {01},
  pages = {1930001},
}

@article{HCY+07dissociation,
  title = {A Dissociation between Moral Judgments and Justifications},
  author = {Hauser, Marc and Cushman, Fiery and Young, Liane and {Kang-Xing Jin}, R. and Mikhail, John},
  year = 2007,
  journal = {Mind \& Language},
  volume = {22},
  number = {1},
  pages = {1--21}
}

@article{HG26Evalues,
  title = {E-Values for Exponential Families: {{The}} General Case},
  author = {Hao, Yunda and Gr{\"u}nwald, Peter},
  year = 2026,
  journal = {Bernoulli},
  volume = {32},
  number = {4},
  pages = {3113--3142}
}

@article{HRMS21Timeuniform,
  title = {Time-Uniform, Nonparametric, Nonasymptotic Confidence Sequences},
  author = {Howard, Steven R. and Ramdas, Aaditya and McAuliffe, Jon and Sekhon, Jasjeet},
  year = 2021,
  journal = {The Annals of Statistics},
  volume = {49},
  number = {2},
  pages = {1055--1080}
}

@article{Joh13Uniformly,
  title = {Uniformly Most Powerful {{Bayesian}} Tests},
  author = {Johnson, Valen E.},
  year = 2013,
  journal = {The Annals of Statistics},
  volume = {41},
  number = {4},
  pages = {1716--1741}
}

@article{KG22Logoptimal,
  title = {Log-Optimal Anytime-Valid {{E}}-Values},
  author = {Koolen, Wouter M. and Gr{\"u}nwald, Peter},
  year = 2022,
  journal = {International Journal of Approximate Reasoning},
  series = {Probability and {{Statistics}}: {{Foundations}} and {{History}}. {{In}} Honor of {{Glenn Shafer}}},
  volume = {141},
  pages = {69--82}
}

@article{KVH+18Many,
  title = {Many {{Labs}} 2: Investigating Variation in Replicability across Samples and Settings},
  year = 2018,
  journal = {Advances in Methods and Practices in Psychological Science},
  volume = {1},
  number = {4},
  pages = {443--490},
  author = {Klein, Richard A. and Vianello, Michelangelo and Hasselman, Fred and Adams, Byron G. and Adams, Reginald B. and Alper, Sinan and Aveyard, Mark and Axt, Jordan R. and Babalola, Mayowa T. and Bahn{\'i}k, {\v S}t{\v e}p{\'a}n and others}
}

@article{PP94case,
  title = {A Case Study on the {{Bayesian}} Analysis of 2 \texttimes{} 2 Tables with All Margins Fixed},
  author = {P{\'e}rez, Mar{\'i}a Egl{\'e}e and Pericchi, Luis Ra{\'u}l},
  year = 1994,
  journal = {Brazilian Journal of Probability and Statistics},
  volume = {8},
  number = {1},
  pages = {27--37}
}

@unpublished{RAG26Optimal,
  title = {Optimal E-Values for Exponential Families: The Nested Case},
  author = {{\noopsort{roos}}{de Roos}, Dante and Arnold, Sebastian and Gr{\"u}nwald, Peter},
  year = 2026,
  note={Forthcoming}
}

@article{RGVS23Gametheoretic,
  title = {Game-Theoretic Statistics and Safe Anytime-Valid Inference},
  author = {Ramdas, Aaditya and Gr{\"u}nwald, Peter and Vovk, Vladimir and Shafer, Glenn},
  year = 2023,
  journal = {Statistical Science},
  volume = {38},
  number = {4},
  pages = {576--601},
}

@article{RW25Hypothesis,
  title = {Hypothesis Testing with {{E}}-Values},
  author = {Ramdas, Aaditya and Wang, Ruodu},
  year = 2025,
  journal = {Foundations and Trends\textsuperscript{\textregistered{}} in Statistics},
  volume = {1},
  number = {1-2},
  pages = {1--390}
}

@book{Sie85Sequential,
  title = {Sequential Analysis: Tests and Confidence Intervals},
  author = {Siegmund, David},
  year = 1985,
  series = {Springer {{Series}} in {{Statistics}}},
  publisher = {Springer},
  address = {New York, NY}
}

@article{TG23Exact,
  title = {Exact Anytime-Valid Confidence Intervals for Contingency Tables and Beyond},
  author = {Turner, Rosanne J. and Gr{\"u}nwald, Peter D.},
  year = 2023,
  journal = {Statistics \& Probability Letters},
  volume = {198},
  pages = {109835},
}

@article{TLG24Generic,
  title = {Generic {{E}}-Variables for Exact Sequential $k$-Sample Tests That Allow for Optional Stopping},
  author = {Turner, Rosanne J. and Ly, Alexander and Gr{\"u}nwald, Peter D.},
  year = 2024,
  journal = {Journal of Statistical Planning and Inference},
  volume = {230},
  pages = {106116},
}

@misc{TM26Optimal,
  title = {Optimal Posterior {{E}}-Values with Non-Convex Parameter Sets with Applications to Voting Systems},
  author = {Tuynman, Adrienne and Mathieu, Timoth{\'e}e},
  year = 2026,
  number = {arXiv:2606.29998},
  eprint = {2606.29998},
  publisher = {arXiv},
  archiveprefix = {arXiv}
}

@book{Vil39Etude,
  title = {{\'Etude critique de la notion de collectif}},
  author = {Ville, Jean},
  year = 1939,
  series = {{Monographies des probabilit\'es}},
  number = {3},
  publisher = {Gauthier-Villars},
  address = {Paris}
}

@article{VW21Evalues,
  title = {E-Values: {{Calibration}}, Combination, and Applications},
  author = {Vovk, Vladimir and Wang, Ruodu},
  year = 2021,
  journal = {The Annals of Statistics},
  volume = {49},
  number = {3},
  pages = {1736--1754}
}

@book{Wal47Sequential,
  title = {Sequential Analysis},
  author = {Wald, Abraham},
  year = 1947,
  publisher = {Wiley},
  address = {New York}
}

@article{WRB20Universal,
  title = {Universal Inference},
  author = {Wasserman, Larry and Ramdas, Aaditya and Balakrishnan, Sivaraman},
  year = 2020,
  journal = {Proceedings of the National Academy of Sciences},
  volume = {117},
  number = {29},
  pages = {16880--16890},
}

@book{Yam23Learning,
  title = {Learning with the Minimum Description Length Principle},
  author = {Yamanishi, Kenji},
  year = 2023,
  publisher = {Springer},
  address = {Singapore}
}

@book{But07Saddlepoint,
  title = {Saddlepoint Approximations with Applications},
  author = {Butler, Ronald W.},
  year = 2007,
  series = {Cambridge Series in Statistical and Probabilistic Mathematics},
  publisher = {Cambridge University Press},
  address = {Cambridge}
}

@book{DR84Methods,
  title = {Methods of Numerical Integration},
  author = {Davis, Philip J. and Rabinowitz, Philip},
  year = 1984,
  series = {Computer Science and Applied Mathematics},
  edition = {2},
  publisher = {Academic Press},
  address = {Orlando}
}

@article{Far12Bernstein,
  title = {The {{Bernstein}} Polynomial Basis: {{A}} Centennial Retrospective},
  author = {Farouki, Rida T.},
  year = 2012,
  journal = {Computer Aided Geometric Design},
  volume = {29},
  number = {6},
  pages = {379--419}
}

@article{GW69Calculation,
  title = {Calculation of {{Gauss}} Quadrature Rules},
  author = {Golub, Gene H. and Welsch, John H.},
  year = 1969,
  journal = {Mathematics of Computation},
  volume = {23},
  number = {106},
  pages = {221--230}
}

@article{HMW+20Array,
  title = {Array Programming with {{NumPy}}},
  author = {Harris, Charles R. and Millman, K. Jarrod and {\noopsort{walt}}{van der Walt}, St{\'e}fan J. and Gommers, Ralf and Virtanen, Pauli and Cournapeau, David and Wieser, Eric and Taylor, Julian and Berg, Sebastian and Smith, Nathaniel J. and Kern, Robert and Picus, Matti and Hoyer, Stephan and {\noopsort{kerkwijk}}{van Kerkwijk}, Marten H. and Brett, Matthew and Haldane, Allan and {\noopsort{r{\'i}o}}{del R{\'i}o}, Jaime Fern{\'a}ndez and Wiebe, Mark and Peterson, Pearu and {G{\'e}rard-Marchant}, Pierre and Sheppard, Kevin and Reddy, Tyler and Weckesser, Warren and Abbasi, Hameer and Gohlke, Christoph and Oliphant, Travis E.},
  year = 2020,
  journal = {Nature},
  volume = {585},
  number = {7825},
  pages = {357--362}
}

@article{VGO+20SciPy,
  title = {{{SciPy}} 1.0: Fundamental Algorithms for Scientific Computing in {{Python}}},
  year = 2020,
  journal = {Nature Methods},
  volume = {17},
  number = {3},
  pages = {261--272},
  author = {Virtanen, Pauli and Gommers, Ralf and Oliphant, Travis E. and Haberland, Matt and Reddy, Tyler and Cournapeau, David and Burovski, Evgeni and Peterson, Pearu and Weckesser, Warren and Bright, Jonathan and others}
}

@preamble{ "\providecommand{\noopsort}[1]{} " }
\newpage
\appendix

\section{Simulated tables for the one-shot, single table setting}\label{app:table}

\begin{table}[h]
	\centering
	\small
	\setlength{\tabcolsep}{4pt}
	\begin{tabular}{@{}lccc@{}}
		\toprule
		Method
		& $n_a=700, n_b=700$
		& $n_a=700, n_b=2800$
		& $n_a=1120, n_b=1120$ \\
		\midrule
		Turner (naive)                          & 1.00   & 1.00   & 1.00 \\
		Turner (split)                          & 2.68   & 13.61  & 16.62 \\
		Turner (split, Beta$(0.18,0.18)$ prior) & 0.92   & 5.29   & 5.71 \\
		UI (mixture)                            & 0.0781 & 0.23   & 0.38 \\
		Fisher $f$-calibrated                   & 6.51   & 25.52  & 31.09 \\
		Fisher $g$-calibrated                   & 9.35   & 28.64  & 33.19 \\
		Conditional (mixture)                   & 5.44   & 26.17  & 33.86 \\
		Conditional (UMP-2,$\alpha=0.05$)       & 14.68  & 63.18  & 79.16 \\
		Conditional (UMP-2,$\alpha=0.01$)       & 13.50  & 83.45  & 109.55 \\
		\midrule
		GRO (oracle, knows $\theta$)            & 29.42  & 169.05 & 226.06 \\
		\bottomrule
	\end{tabular}
	\caption{Different e-values for three synthetic designs with event rates
		$(\theta_a,\theta_b)=(0.22,0.28)$, as geometric means over $1000$ sampled
		tables; Turner (split) uses mini-batches $(1,1)$, $(1,4)$ and $(1,1)$,
		respectively, averaged over 5000 random splits of each table.}
	\label{tab:synthetic-tables}
\end{table}

\newpage
\section{Figures}\label{app:figures}
\begin{figure}[hbt]
	\begin{subfigure}[t]{0.48\linewidth}
		\centering
		\includegraphics{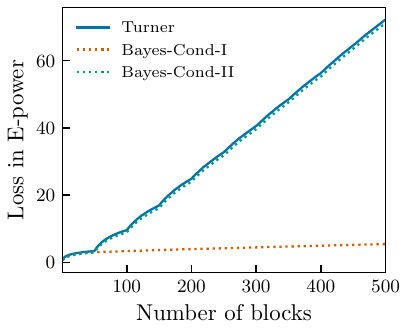}
		\caption{$\delta=2\log(7/3)$, $10$ equidistant change points.}
	\end{subfigure}
	\hfill
	\begin{subfigure}[t]{0.48\linewidth}
		\centering
		\includegraphics{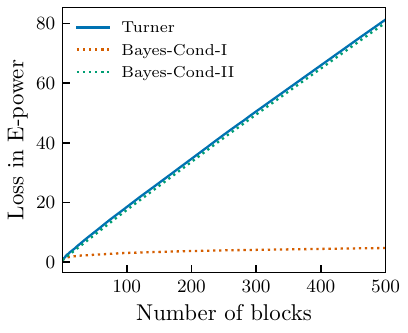}
		\caption{$\delta=2\log(7/3)$, $100$ equidist.\ change points.}
	\end{subfigure}
	\begin{subfigure}[t]{0.48\linewidth}
		\centering
		\includegraphics{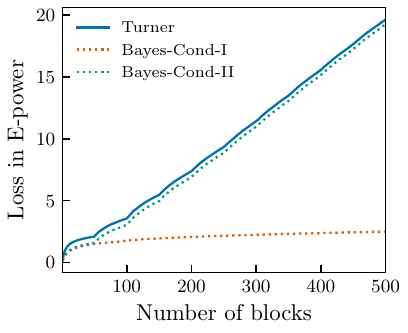}
		\caption{$\delta=2\log(3/2)$, $10$ equidistant change points.}
	\end{subfigure}
	\hfill
	\begin{subfigure}[t]{0.48\linewidth}
		\centering
		\includegraphics{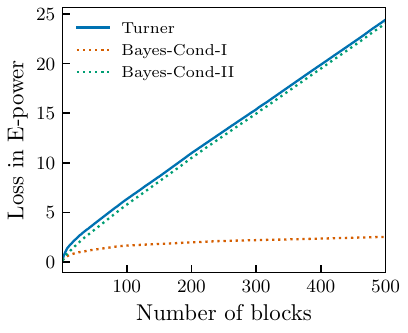}
		\caption{$\delta=2\log(3/2)$, $100$ equid.\ change points.}
	\end{subfigure}
	\caption{Loss in E-power relative to the oracle $S_{\GRO}$ under log utility, for fixed group sizes $(n_a,n_b)=(5,5)$. Each line shows the average over $1000$ independent replications. In each setting, the data-generating parameters $(\theta_a,\theta_b)$ change at the specified change points while the log odds ratio remains fixed. At each change point, a new value of $\theta_a$ is drawn from a uniform distribution, and the corresponding $\theta_b$ is determined by the fixed log odds ratio.}
	\label{fig:changing-mean2}
\end{figure}

\begin{figure}[p]
	\centering
	\includegraphics{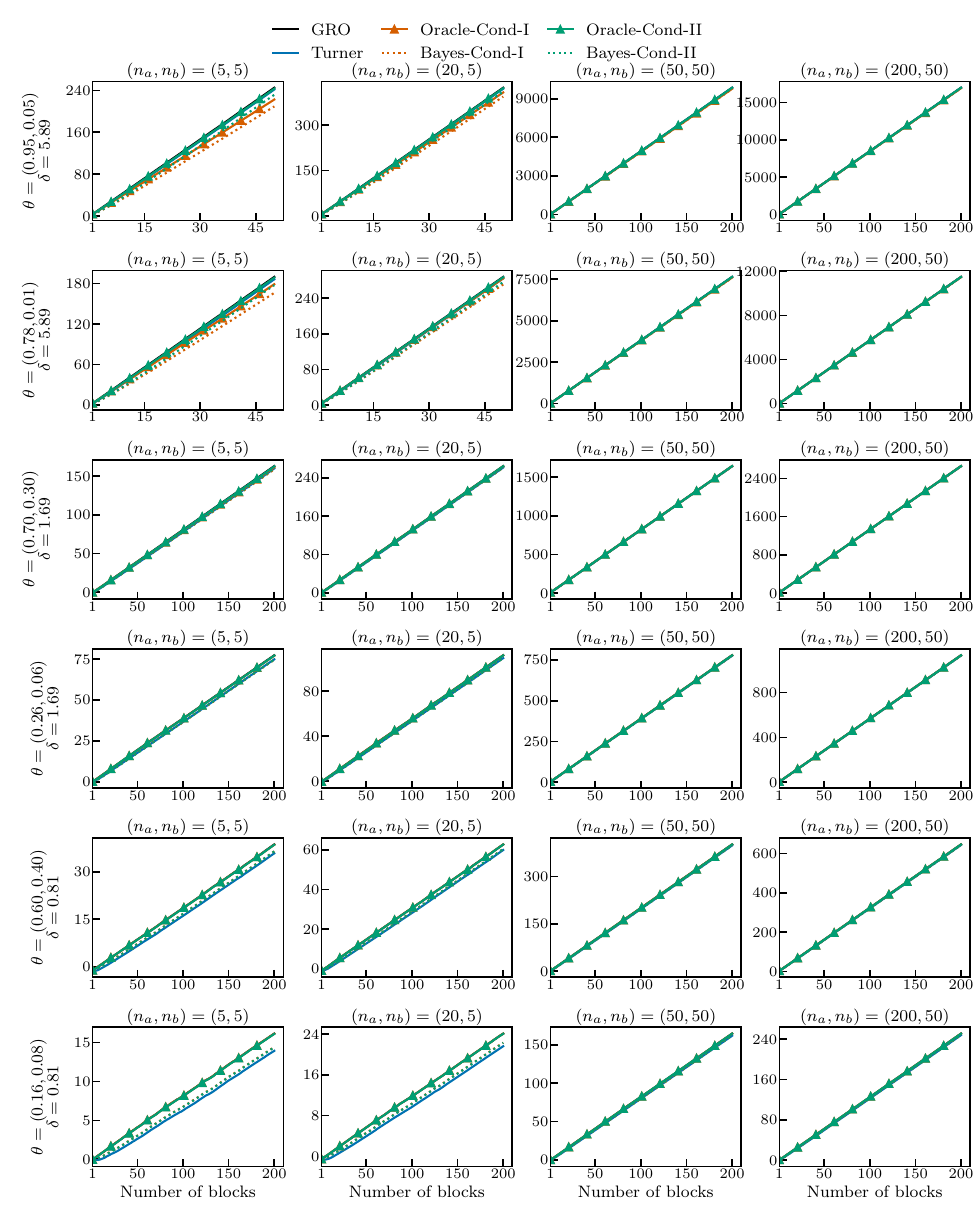}
	\caption[Accumulated log evidence]{Empirical expected (log) evidence of GRO (black), sequential Turner (blue), Cond-I (orange), Cond-II (green), averaged over $1000$ simulated runs; higher is better. Oracle methods plug in the true data generating $\delta$, drawn as solid lines with triangles. Bayes variants are drawn as dotted lines and start from a standard Gaussian distribution. Every method uses the UMP e-value on the first block. Rows and columns as described in Figure~\ref{fig:gain}.}
	\label{fig:evidence}
\end{figure}

\begin{figure}[p]
	\centering
	\includegraphics{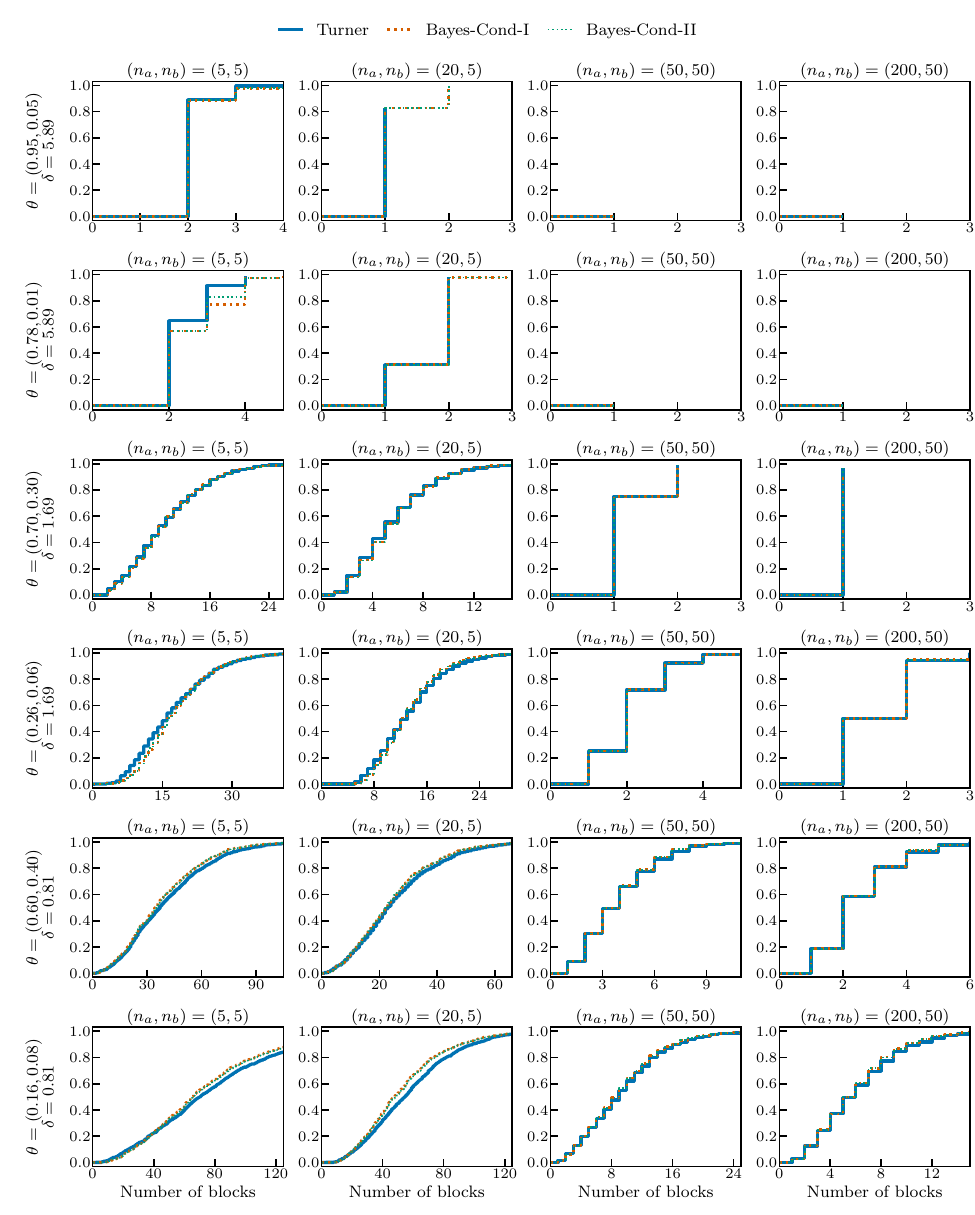}
	\caption[Empirical distribution of stopping times]{Empirical distribution of the stopping time $\tau$, the first block at which the accumulated e-value reaches $1/\alpha = 100$, for sequential Turner (blue, solid), Bayes-Cond-I (orange, dotted), and Bayes-Cond-II (green, dotted) at $\alpha = 0.01$. For the conditional methods, only the Bayes versions are shown, using a standard Gaussian prior on $\delta$. Every method uses the UMP e-value on the first block. Rows and columns as described in Figure~\ref{fig:gain}.}
	\label{fig:stoppingtime}
\end{figure}

\section{Alternative sequential conditional e-variables}\label{app:cond-II}
\cite{HG26Evalues} show that, in the exponential-family setting, conditional e-variables are particularly attractive because they are asymptotically nearly optimal: the loss in expected logarithmic growth relative to the theoretically optimal GRO e-variable remains bounded by a constant as the sample size grows. This is a strong property when considering a single e-variable at an increasing sample size. However, the same property points to a potential drawback when multiplying conditional e-variables across batches: At each new batch, we may incur another constant loss, so that the cumulative loss can grow linearly with the number of batches. This behavior is well illustrated in the experiments of Section~\ref{sec:comparison} and suggests a natural alternative as already indicated in the main text: rather than multiplying individual e-variables computed separately for each batch, one could first merge the data observed so far and, for some mixture distribution $W$, at each time $t$ compute the conditional e-variable $S_{\cond(W)}(B^t)$ directly from the full data $B^t$. However, the resulting sequence $(S_{\cond(W)}(B^t))_{t\in\N}$ is in general not an e-process, and hence no longer guarantees the anytime-valid Type-I error control in~\eqref{eq:ville}. This drawback can be readily overcome by appropriately normalizing the increments
\begin{equation*}
	I_t = \frac{S_{\cond(W)}(B^t)}{S_{\cond(W)}(B^{t-1})}, \quad t\in \N\,,
\end{equation*}
(with $S_{\cond(W)}(B^{0}):=1$) with their worst-case conditional expectation under the null, that is
\begin{equation}\label{eq:normalizing-constants-for-bayes-cond-II}
	c_t = \sup_{P \in \calP} \E_{B_t \sim P}[I_t \mid B^{t-1}]\,,
\end{equation}
ensuring that
\begin{equation}\label{eq:bayes-cond-II-sequential-evariables}
	S'_{\cond(W)}(B^t)=\frac{I_t}{c_t}, \quad t\in \N\,,
\end{equation}
forms a sequence of conditional e-variables. By construction, their cumulative product equals $S_{\cond(W)}(B^t)$ normalized by the product of all $c_\ell$ for $\ell\leq t$, that is
\begin{equation}\label{eq:bayes-cond-II-cumulative-product}
	\prod_{\ell=1}^t S'_{\cond(W)}(B^\ell) = S_{\cond(W)}(B^t) \left( \prod_{\ell=1}^t \frac{1}{c_\ell}\right), \quad t\in \N\,.
\end{equation}

The prior $W$ stays fixed across batches $t$ since the Bayesian updating is implicit in the marginalization over the full data $B^t$ at time $t$: the increments $I_\ell$ telescope, so that, apart from the normalizing constants, the cumulative product~\eqref{eq:bayes-cond-II-cumulative-product} is the mixture e-variable $S_{\cond(W)}(B^t)$ of the cumulative table with respect to the fixed prior $W$.

Our experiments show that the normalizing constants $c_t$ are not much larger than one at small sample sizes and tend to one for increasing $t$ such that the e-process conversion of the conditional e-variable $S_{\cond(W)}(B^t)$ does not cost us too much. We denote the given approach as \emph{Bayes Cond-II}.

This approach is computationally expensive, since, in addition to mixing $S_{\cond(\delta)}(B^t)$ over the prior $W$, we must compute the normalizing constant~\eqref{eq:normalizing-constants-for-bayes-cond-II} at each time $t$. This requires both maximizing over $\theta_0\in[0,1]$ and evaluating the conditional expectation of $I_t$ with all entries of $B^{t-1}$ held fixed. We refer to Appendix~\ref{app:mixture-integrals} for details on the practical implementation.

While for the fixed mean problem its behavior for the second and subsequent tables is in the same `ball park' as that of Bayes Cond-I and Turner (see Figure~\ref{fig:gain}, Figure~\ref{fig:evidence} and Figure~\ref{fig:stoppingtime}), we were initially surprised to find that it is not robust to the changing means setting as described in Section~\ref{sec:changing-means}, Figures~\ref{fig:changing-mean} and~\ref{fig:changing-mean2}. Some thought revealed the underlying cause, which is best explained by an example: consider a sequence consisting of just two tables $B_1$ and $B_2$, each summarizing $n$ outcomes, with $n_{a,1}= n_{a,2}= n_{b,1}=n_{b,2}= n/2$, and data sampled from an alternative with fixed log odds ratio $\delta$ yet $\theta_{a,1}=1-\theta_{b,2}$. For concreteness we can take $\delta_2 = 2 \log (7/3)$ and $(\theta_{a,1},\theta_{b,1})= (0.26,0.06)$ as depicted in Figure~\ref{fig:visualize-param}, where $(\theta_{a,1},\theta_{b,1})$ is the dot in the lower left corner of the $\delta_2$-curve, and $(\theta_{a,2},\theta_{b,2})= (0.94,0.74)$ is its mirror image (not depicted), at equal distance from the centered dot but in the other direction.
Then both tables $B_1, B_2$ correspond to the same $\delta= \delta_2$, yet their means are different. Now, applying Bayes Cond-II essentially amounts to lumping the tables together and providing a conditional likelihood (normalized to make it an e-process) for $B' := B_1+B_2$. But, as can be seen from Figure~\ref{fig:visualize-param}, this new table corresponds to parameters $(\theta'_a,\theta'_b) = (1/2 (\theta_{a,1} + \theta_{a,2}), 1/2 (\theta_{b,1} + \theta_{b,2})) = ((0.26+ 0.94)/2, (0.06+ 0.74)/2)= (0.6, 0.4)$, which corresponds to the dot on the middle of the $\delta_3$-curve, and hence to a log odds ratio with a significantly smaller effect $\delta = 2 \log (3/2)$. Thus, the expected logarithmic growth of Bayes Cond-II, which mixes conditional e-variables for the joint table $B'$ over $\delta$ cannot be much larger than the expected growth obtained with the oracle $\delta = 2 \log (3/2)$ on $B'$, which must be significantly smaller than the sum of expected logarithmic growths obtained with the GRO e-variable for each table separately. By the results of \cite{HG26Evalues}, Bayes Cond-I will give us an e-variable with expected growth per table quite close to this GRO e-variable, which therefore must be significantly larger than the expected growth of Bayes Cond-II, which treats the tables jointly as a single one.

\section{The normalized maximum likelihood approach as an alternative to Bayes}\label{app:NML}
As an alternative to the Bayesian construction considered in the main text, one may use a normalized maximum likelihood (NML) approach. Both methods address the same basic problem: rather than fixing a single value of the effect parameter $\delta$, they adapt the conditional e-variable to values of $\delta$ that are well supported by the observed data, while correcting for the resulting data dependence. The Bayesian approach achieves this by averaging over $\delta$ with respect to a prior, whereas NML uses the maximum likelihood estimate and an appropriate normalization. The latter can be computationally attractive, since it avoids integration over the parameter space. In our numerical investigations, however, we focus on the Bayesian construction introduced in the main text, which is more flexible and already provides the desired data-adaptive alternative. We therefore present NML here mainly as a natural alternative construction.

Ideally, we would like to choose $\delta$ such that the numerator in \eqref{eq:def-cond-e-variable} is as large as possible, which is achieved by the MLE, denoted by $\widehat{\delta}(Y_a)$, for the given data. However, $S_{\cond(\widehat{\delta}(Y_a))}$ is not an e-variable in general, since usually $\E_P[S_{\cond(\widehat{\delta}(Y_a))}]\gg1$ for $P\in \calP$. Nevertheless, by appropriately scaling, we obtain the \emph{normalized maximum likelihood (NML)} conditional e-variable
\begin{equation*}\label{eq:def-conditional-e-variable-NML}
	S_{\cond(\NML)}(Y_a) = S_{\cond(\widehat{\delta}(Y_a))}(Y_a)\cdot\frac{1}{\sum_{k=\gammamin}^{\gammamax} f_{\FN(\widehat{\delta}(k))}(k)}\,,
\end{equation*}
where $\widehat{\delta}(k)$ denotes the MLE for $f_{\FN(n_a,n_b,n_1,\delta)}$ with outcome $k\in \{\gammamin, \ldots, \gammamax\}$. The normalized maximum likelihood approach has been derived within the \emph{Minimum Description Length (MDL)} approach to statistical model selection and prediction \citep{Yam23Learning,GR19Minimum} and often combined with some \emph{luckiness function}, where we replace $\widehat{\delta}(k)$ and $\widehat{\delta}(Y_a)$, with the MLEs with respect to the modified data where $n'_a= n_a+ k_a, n'_b = n_b + k_b$, $n'_1 = n_1+k_1$, for some $k_a,k_b,k_1\geq0$ with the default choice $k_a=k_b=k_1=1$. Classic results in MDL theory for unconditional settings with simple nulls indicate that, for large enough sample sizes, and under regularity conditions, the log Bayes marginal likelihood based on Jeffreys' prior will become equal, up to $o(1)$, to the log NML e-variable. Although these classic results do not cover the present conditional setting, they suggest that NML and Bayesian methods will behave similarly.
Also for the NML approach we want to predictably update the MLE, which suggests using the sequential e-values
\begin{equation*}\label{eq:def-conditional-e-variable-NML-sequential}
	S_{\cond(\NML),t} = S_{\cond(\widehat{\delta}(Y_a^t)),t}(Y_{a,t})\cdot\frac{1}{\sum_{k=\gamma_{t}^-}^{\gammamax_{t}} f_{\FN(n_{a,t},n_{b,t},N_{1,t},\widehat{\delta}(k))}(k)}\,,
\end{equation*}
where $\gammamin_t=\max\{0,N_{1,t} - n_{b,t}\}$ and $ \gammamax_t = \min\{N_{1,t}, n_{a,t}\}$, and $\widehat{\delta}(Y_a^t)$, and $\widehat{\delta}(k)$ denote the MLE for the full data $B^t$ with respect to $f_{\FN(n_{a}^t,n_{b}^t,N_{1}^t,\delta)}$ for $Y_a^t$ and $Y_a^{t-1}+k$, respectively.

\section{Incorporating a minimum clinically relevant effect size}\label{app:minimal-effect-size}

In many practical applications, for example in clinical trials, the alternative of interest is restricted to $\theta_a$ and $\theta_b$ that differ by at least a minimum clinically relevant effect size.
In this section, we explain how our methods directly extend to this situation.

\begin{figure}[hbt]
	\centering
	\includegraphics{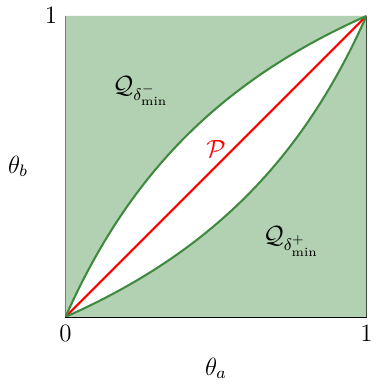}
	\caption{Restricted alternative with minimum clinically relevant effect size $\delta_{\min}>0$.}
	\label{fig:visualize-parameter-spaces}
\end{figure}

Assume that, rather than considering the whole alternative $\calQ$ given at \eqref{eq:alternative-hypothesis}, we want to collect evidence against the null in the case that data are generated by some distribution in
\begin{equation*}\label{eq:alternative-hypothesis-minimal-effect-size}
	\calQ_{\delta_{\min}}=\{P_{(\theta_a,\theta_b)}\mid (\theta_a,\theta_b)\in \Theta, |\delta(\theta_a,\theta_b)|> \delta_{\min}\}\,,
\end{equation*}
where $\delta(\theta_a,\theta_b)$ denotes the log odds ratio~\eqref{eq:logodds} for $(\theta_a,\theta_b)$, and $\delta_{\min}>0$ denotes some user defined minimum relevant effect size. In this case, the mixture conditional e-variable~\eqref{eq:def-conditional-e-variable-bayes} is simply computed using a prior supported on the restricted alternative parameter space $\{\delta\in\R:|\delta|>\delta_{\min}\}$. Analogously, if we want to show that the treatment has a positive or negative effect, we consider the one-sided alternatives
\begin{equation*}\label{eq:alternative-hypothesis-minimal-effect-size-one-sided}
	\calQ_{\delta_{\min}^+}=\{P_{(\theta_a,\theta_b)}\mid (\theta_a,\theta_b)\in \Theta, \delta> \delta_{\min}\}, \qquad \calQ_{\delta_{\min}^-}=\{P_{(\theta_a,\theta_b)}\mid (\theta_a,\theta_b)\in \Theta, \delta< -\delta_{\min}\}\,,
\end{equation*}
which are visualized in Figure~\ref{fig:visualize-parameter-spaces}.

\section{Computation of a conditional mixture e-variable}\label{app:mix-how}

The conditional mixture e-variable~\eqref{eq:def-conditional-e-variable-bayes} and its sequential versions of Section~\ref{sec:seq} and Appendix~\ref{app:cond-II} all require integrals over $\delta$ that have no closed form. The next three appendices describe how we compute them. This appendix treats the basic building block, the mixture e-variable of a single table under a Gaussian prior. Appendix~\ref{app:normalization-constants} deals with the one quantity whose cost depends on the size of the table, the partition function of Fisher's noncentral hypergeometric distribution, and shows how to evaluate it on the log scale at a cost independent of the table size. Appendix~\ref{app:mixture-integrals} assembles these pieces into the sequential procedures Bayes Cond-I and Bayes Cond-II; for the latter, the worst-case expectation~\eqref{eq:normalizing-constants-for-bayes-cond-II} requires many such integrals per batch and a maximization over the null.

\paragraph{The integrand.}
For integers $a,b\geq0$ and $0\leq s\leq a+b$, write
\begin{equation}\label{eq:norm-Z-definition}
	Z(\delta;a,b,s) := \sum_{r=\max\{0,s-b\}}^{\min\{s,a\}}\binom{a}{r}\binom{b}{s-r}e^{\delta r}
\end{equation}
for the partition function of Fisher's noncentral hypergeometric distribution~\eqref{eq:fishernon} of a table with group sizes $a,b$ and $s$ ones in total. Then $S_{\cond(\delta)}(y_a)=e^{\delta y_a}Z(0;n_a,n_b,n_1)/Z(\delta;n_a,n_b,n_1)$, and for a Gaussian prior $W=\mathcal{N}(m,\sigma^2)$ the quantity to be computed is
\begin{equation}\label{eq:mix-target}
	S_{\cond(W)}(y_a) = \frac{Z(0;n_a,n_b,n_1)}{\sqrt{2\pi\sigma^{2}}}\int_\R e^{g(\delta)}\diff\delta\,,
\end{equation}
where
\begin{equation}\label{eq:mix-log-integrand}
	g(\delta) := \delta y_a - \log Z(\delta;n_a,n_b,n_1) - \frac{(\delta-m)^{2}}{2\sigma^{2}}\,.
\end{equation}
Because $\log Z(\,\cdot\,;n_a,n_b,n_1)$ is the cumulant generating function of the exponential family~\eqref{eq:fishernon}, its derivatives are the cumulants of $K\sim\textup{FN}(n_a,n_b,n_1,\delta)$, whence
\begin{equation*}\label{eq:mix-CGF-derivatives}
	g'(\delta) = y_a - \E_\delta[K] - \frac{\delta-m}{\sigma^{2}}\,,
	\qquad
	g''(\delta) = -\operatorname{Var}_\delta[K] - \frac{1}{\sigma^{2}} < 0\,.
\end{equation*}
The integrand is strictly log-concave and vanishes at $\pm\infty$, so $g$ has a unique mode $\widehat\delta$, reached in a few Newton steps
\begin{equation}\label{eq:mix-newton}
	\delta \;\leftarrow\; \delta
	+ \frac{y_a-\E_\delta[K]-(\delta-m)/\sigma^{2}}{\operatorname{Var}_\delta[K]+1/\sigma^{2}}\,.
\end{equation}
We write $H:=-g''(\widehat\delta)>0$ for the curvature at the mode. Both approximations below use $\widehat\delta$ to locate the mass and $H$ to set its scale.

\paragraph{Laplace approximation.}
Expanding at the mode,
\begin{equation*}\label{eq:mix-taylor}
	g(\delta) = g(\widehat\delta) - \frac{H}{2}\bigl(\delta-\widehat\delta\bigr)^{2} + R_3(\delta)\,,
	\qquad R_3(\delta)=O\bigl(\lvert\delta-\widehat\delta\rvert^{3}\bigr)\,.
\end{equation*}
Dropping $R_3$ leaves a Gaussian kernel that integrates to $\sqrt{2\pi/H}$, and with the constants of \eqref{eq:mix-target} restored
\begin{equation}\label{eq:mix-laplace}
	\log S_{\cond(W)}(y_a) \approx \log Z(0;n_a,n_b,n_1) + g(\widehat\delta) - \frac12\log\bigl(\sigma^{2}H\bigr)\,.
\end{equation}
This costs a mode search and one curvature evaluation. Its ratio to the exact value is $1+O(H^{-1})$ when the higher derivatives of $g$ scale like $H$, as they do with the table size, since the cubic term is odd and cancels at leading order. The approximation has no tuning parameter, however, and what it discards is precisely the skewness and heavier-tail behavior of the integrand, which is most pronounced for small tables and extreme margins; in our runs, the resulting log e-values departed from the quadrature reference below by up to a few units in the third decimal.

\paragraph{Adaptive Gauss--Hermite quadrature.}
Instead, we keep $R_3$ and use the substitution $z=\sqrt{H/2}\,(\delta-\widehat\delta)$, which yields the identity
\begin{equation}\label{eq:mix-GH-identity}
	\int_\R e^{g(\delta)}\diff\delta
	= e^{g(\widehat\delta)}\sqrt{\frac{2}{H}}\int_\R e^{-z^{2}}r(z)\diff z\,,
	\qquad
	r(z) := \exp\Bigl\{g\bigl(\widehat\delta+\sqrt{2/H}\,z\bigr)-g(\widehat\delta)+z^{2}\Bigr\}\,,
\end{equation}
in which the Gaussian kernel is factored out rather than fitted and $r$ is the ratio of the integrand to that kernel. Centering at the mode and rescaling by the curvature annihilate the constant, linear and quadratic terms of $g$, so that $r(0)=1$ and, as $z\to0$,
\begin{equation*}\label{eq:mix-GH-correction}
	\log r(z) = c_3z^{3}+c_4z^{4}+O(z^{5})\,,
	\qquad
	c_r = \frac{g^{(r)}(\widehat\delta)}{r!}\Bigl(\frac{2}{H}\Bigr)^{r/2}\,.
\end{equation*}
Thus, $r$ carries exactly what the Laplace approximation drops. Since neither the linear term nor the Gaussian prior in \eqref{eq:mix-log-integrand} contributes beyond second order, $g^{(r)}(\widehat\delta)$ is, for $r\geq3$, minus the $r$-th cumulant of $K$ at $\widehat\delta$: the correction is driven by the skewness and kurtosis of the conditional likelihood alone.

The Gauss--Hermite rule with nodes $z_1,\ldots,z_J$ (the roots of the $J$-th Hermite polynomial) and weights $\lambda_1,\ldots,\lambda_J$ integrates $e^{-z^2}$ times any polynomial of degree at most $2J-1$ exactly, with error $\frac{J!\sqrt\pi}{2^{J}(2J)!}\,r^{(2J)}(\xi)$ for some $\xi\in\R$ \citep{DR84Methods}. Applying it to \eqref{eq:mix-GH-identity} on the log scale, with $\operatorname{LSE}$ the log-sum-exp, and restoring the constants of \eqref{eq:mix-target},
\begin{multline}\label{eq:mix-GH-log}
	\log S_{\cond(W)}(y_a)
	\approx \log Z(0;n_a,n_b,n_1) - \tfrac12\log(2\pi\sigma^{2}) + g(\widehat\delta) + \tfrac12\log\tfrac{2}{H}\\
	+ \operatorname*{LSE}_{1\leq\ell\leq J}
	\Bigl\{\log \lambda_\ell + g\bigl(\widehat\delta+\sqrt{2/H}\,z_\ell\bigr) - g(\widehat\delta) + z_\ell^{2}\Bigr\}\,.
\end{multline}
Three properties make \eqref{eq:mix-GH-log} the method of choice.
\begin{enumerate}[(i)]
	\item \emph{It refines Laplace.} For $J=1$ the node and weight are $z_1=0$ and $\lambda_1=\sqrt\pi$, and \eqref{eq:mix-GH-log} reduces to \eqref{eq:mix-laplace} exactly: Laplace is the rule that replaces $r$ by $r(0)=1$. Each further node buys two degrees of exactness, so the accuracy is a tuning parameter rather than a fixed rate. Nodes and weights are computed once by the Golub--Welsch algorithm \citep{GW69Calculation}, e.g.\ \texttt{numpy.polynomial.hermite.hermgauss} \citep{HMW+20Array}, whose convention (weight $e^{-z^2}$) is the one used here.
	\item \emph{It is adaptive.} The nodes $\delta_\ell=\widehat\delta+\sqrt{2/H}\,z_\ell$ move with the mode and shrink with the curvature. A fixed grid, or a rule centered on the prior, would have to resolve a peak of width $H^{-1/2}$ wherever the data drive it; since the peak narrows and drifts as tables grow, such a grid would have to grow with the table. The adapted rule keeps $J$ fixed, so that one mixture integral costs $J$ evaluations of $g$ plus three or four Newton steps, each requiring the mean and variance of $K$, whatever the size of the table.
	\item \emph{It is robust to the centering.} Identity \eqref{eq:mix-GH-identity} holds for \emph{any} $\widehat\delta\in\R$ and $H>0$; only the efficiency of the rule, not its correctness, depends on their proximity to the true mode and curvature. The mean and variance in \eqref{eq:mix-newton} may therefore be replaced by the $O(1)$ approximations~\eqref{eq:norm-mean-var} of Appendix~\ref{app:normalization-constants}.
\end{enumerate}
In our implementation, we use $J=32$; the resulting e-values agree with those obtained using a $64$-node rule to within $10^{-13}$.

Every evaluation of $g$ requires $\log Z(\delta;n_a,n_b,n_1)$, and every Newton step its first two derivatives in $\delta$. For a single small table these are short sums. The next appendix shows that for large tables they are neither short nor numerically harmless, and how they are nevertheless evaluated in constant time.

\section{Fast evaluation of the partition function}\label{app:normalization-constants}

\subsection{Why one evaluation must be cheap}\label{app:norm-why}

Computed directly, the sum~\eqref{eq:norm-Z-definition} has $\min\{s,a\}-\max\{0,s-b\}+1$ terms. This is harmless for a single table of moderate size, but not for Bayes Cond-II (Appendix~\ref{app:mix-why}), where the table is the \emph{cumulative} table $(a,b,s)=(n_a^t,n_b^t,N_1^t)$, whose margins grow linearly in $t$, and where the partition function is evaluated at the order of $10^4$ times per batch. For large tables, moreover, the individual terms of the sum exceed the range of double-precision numbers (for $a=b=s=3000$ and $\delta=1.5$ the largest term is of order $e^{6813}$), so that the sum has to be formed term by term on the log scale, which makes each evaluation more expensive still. The approximation below avoids the sum altogether and evaluates $\log Z$ at a cost that does not depend on the size of the table.

\subsection{An exact rewriting by exponential tilting}\label{app:norm-tilting}

The partition function is a polynomial coefficient: with $\omega:=e^{\delta}$ and $n:=a+b$,
\begin{equation*}\label{eq:norm-coefficient}
	G(z) := (1+\omega z)^{a}(1+z)^{b} = \sum_{s=0}^{n} Z(\delta;a,b,s)\,z^{s}\,.
\end{equation*}
For any $\rho>0$, rescaling $z\mapsto\rho z$ and normalizing by $G(\rho)=\sum_s Z(\delta;a,b,s)\rho^s$ turns the coefficient sequence into a probability distribution on $\{0,\ldots,n\}$, and the factorized form of $G$ identifies which one:
\begin{equation}\label{eq:norm-PGF}
	\frac{G(\rho z)}{G(\rho)}
	= \Bigl(\frac{1+\omega\rho z}{1+\omega\rho}\Bigr)^{\!a}\Bigl(\frac{1+\rho z}{1+\rho}\Bigr)^{\!b}
	= \bigl(1-p_a+p_a z\bigr)^{a}\bigl(1-p_b+p_b z\bigr)^{b}
	= \E\bigl[z^{X_\rho+Y_\rho}\bigr]\,,
\end{equation}
where
\begin{equation}\label{eq:norm-tilted-probs}
	p_a := \frac{\omega\rho}{1+\omega\rho},\qquad p_b := \frac{\rho}{1+\rho},\qquad
	X_\rho\sim\mathrm{Bin}(a,p_a),\quad Y_\rho\sim\mathrm{Bin}(b,p_b)\ \text{independent}\,.
\end{equation}
The rescaled polynomial is the probability generating function of a sum of two independent binomials. Comparing the coefficients of $z^s$ on both sides of \eqref{eq:norm-PGF}, $Z(\delta;a,b,s)\rho^s/G(\rho)=\P(X_\rho+Y_\rho=s)$, that is,
\begin{equation}\label{eq:norm-exact-tilting}
	Z(\delta;a,b,s) = \frac{(1+\omega\rho)^{a}(1+\rho)^{b}}{\rho^{\,s}}\;\P\bigl(X_\rho+Y_\rho=s\bigr)\,,
	\qquad \rho>0\,.
\end{equation}
Nothing has been approximated and $\rho$ is still free: the partition function has been rewritten as an explicit constant times a single lattice probability.

\subsection{Saddlepoint approximation}\label{app:norm-saddle}

The law of $X_\rho+Y_\rho$ concentrates around its mean, so the probability in \eqref{eq:norm-exact-tilting} is largest, and its Gaussian approximation most accurate, when $s$ sits at the mean. We therefore choose $\rho=\widehat z$ as the solution of
\begin{equation}\label{eq:norm-saddle}
	s = a\,\frac{\omega\widehat z}{1+\omega\widehat z} + b\,\frac{\widehat z}{1+\widehat z} = a p_a + b p_b\,,
\end{equation}
where from now on $p_a,p_b$ denote the tilted probabilities \eqref{eq:norm-tilted-probs} at $\rho=\widehat z$. The right-hand side increases strictly from $0$ to $n$ as $\rho$ runs over $(0,\infty)$, so $\widehat z$ exists and is unique for every $0<s<n$ (for $s\in\{0,n\}$ the sum \eqref{eq:norm-Z-definition} has a single term), and is found by a scalar Newton or bracketing iteration (e.g.\ \texttt{scipy.optimize.brentq}, \citealp{VGO+20SciPy}) in a handful of steps. Equation~\eqref{eq:norm-saddle} is the saddlepoint condition: since a probability is at most one, \eqref{eq:norm-exact-tilting} gives the Chernoff bound $Z(\delta;a,b,s)\leq G(\rho)/\rho^s$ for every $\rho>0$, and $\widehat z$ minimizes its right-hand side.

The probability itself is supplied by the local central limit theorem for lattice variables \citep{But07Saddlepoint}. The cumulants of $X_{\widehat z}+Y_{\widehat z}$ are
\begin{equation*}\label{eq:norm-cumulants}
	\kappa_m = a\,p_a(1-p_a)\,\pi_m(p_a) + b\,p_b(1-p_b)\,\pi_m(p_b)\,,
\end{equation*}
where $\pi_2\equiv1$, $\pi_3(p)=1-2p$ and $\pi_4(p)=1-6p+6p^{2}$, and with the standardized cumulants $\lambda_3:=\kappa_3/\kappa_2^{3/2}$ and $\lambda_4:=\kappa_4/\kappa_2^{2}$,
\begin{equation}\label{eq:norm-LCLT}
	\P\bigl(X_{\widehat z}+Y_{\widehat z}=s\bigr)
	= \frac{1}{\sqrt{2\pi\kappa_2}}\Bigl(1+\frac{\lambda_4}{8}-\frac{5\lambda_3^{2}}{24}+O(n^{-2})\Bigr)\,,
\end{equation}
the leading term being the Gaussian density at its mean and the bracket the first Edgeworth correction, which is $O(n^{-1})$. Inserting \eqref{eq:norm-LCLT} into \eqref{eq:norm-exact-tilting} yields the approximation actually evaluated,
\begin{multline}\label{eq:norm-saddlepoint}
	\log Z(\delta;a,b,s)
	\approx a\log(1+\omega\widehat z)+b\log(1+\widehat z)-s\log\widehat z\\
	-\tfrac12\log\bigl(2\pi\kappa_2\bigr)
	+\log\Bigl(1+\frac{\lambda_4}{8}-\frac{5\lambda_3^{2}}{24}\Bigr)\,,
\end{multline}
every ingredient of which is a closed-form function of $(a,b,\omega,\widehat z)$: the cost is $O(1)$ in the table size, and the log scale is built in. The relative error of \eqref{eq:norm-saddlepoint} is $O(n^{-2})$, against $O(n^{-1})$ without the correction term.
When the support of $K$ has at most $16$ points, the log partition function, $\log Z$, is computed exactly from \eqref{eq:norm-Z-definition}; beyond that we use the saddlepoint approximation \eqref{eq:norm-saddlepoint} so that the computational cost of $\log Z$ stays constant. Since the support of the cumulative table grows with $n$, in practice only the first few blocks are evaluated exactly.

The same tilted representation delivers the mean and variance required in the Newton step \eqref{eq:mix-newton}. Conditionally on $X_{\widehat z}+Y_{\widehat z}=s$, $X_{\widehat z}$ has the law $\textup{FN}(a,b,s,\delta)$ of $K$, and Gaussian conditioning gives
\begin{equation}\label{eq:norm-mean-var}
	\E_\delta[K] \approx a p_a,\qquad
	\operatorname{Var}_\delta[K]\approx\frac{v_a v_b}{v_a+v_b},\qquad v_a:=a p_a(1-p_a),\ v_b:=b p_b(1-p_b)\,,
\end{equation}
both with relative error $O(n^{-1})$. By property~(iii) of Appendix~\ref{app:mix-how} this accuracy is more than sufficient to center and scale the quadrature, so that the evaluation of a mixture e-variable is entirely free of sums over the table.

\section{Sequential computation: Bayes Cond-I and Cond-II}\label{app:mixture-integrals}

\subsection{Bayes Cond-I: one mixture integral per batch}\label{app:seq-cond-I}

Bayes Cond-I reports the product of the e-variables $S_{\cond(W_t)}(B_t)$ of~\eqref{eq:def-conditional-e-variable-bayes-sequential}, where $W_1=W$ is the initial prior and $W_t$ the posterior of $\delta$ given $B^{t-1}$ under the conditional likelihoods $\prod_{\ell<t} f_{\FN(n_{a,\ell},n_{b,\ell},N_{1,\ell},\delta)}(Y_{a,\ell})$. Since the denominators $f_{\FN(n_{a,\ell},n_{b,\ell},N_{1,\ell},0)}(Y_{a,\ell})$ do not depend on $\delta$, this posterior is equally the prior reweighted by the conditional e-variables observed so far, $\diff W_t(\delta)\propto \prod_{\ell<t}S_{\cond(\delta)}(B_\ell)\diff W(\delta)$. Writing
\begin{equation*}\label{eq:seq-cond-I-cumulative}
	M_t := \int_\R \prod_{\ell=1}^{t} S_{\cond(\delta)}(B_\ell)\diff W(\delta),\qquad M_0:=1\,,
\end{equation*}
we therefore have $S_{\cond(W_t)}(B_t)=M_t/M_{t-1}$, and the product telescopes:
\begin{equation*}\label{eq:seq-cond-I-telescoping}
	\prod_{\ell=1}^{t} S_{\cond(W_\ell)}(B_\ell) = M_t,\qquad t\in\N\,.
\end{equation*}
The posterior thus never has to be formed explicitly: the accumulated evidence of Bayes Cond-I is a single mixture, with respect to the \emph{initial} prior, of the product of the per-batch conditional e-variables.

Computationally, $M_t$ is an integral of the same form as \eqref{eq:mix-target}, with the constants $\log Z(0;\cdot)$ absorbed into the log-integrand
\begin{equation}\label{eq:seq-cond-I-integrand}
	g_t(\delta) := \sum_{\ell=1}^{t}\Bigl(\delta Y_{a,\ell} - \log Z(\delta;n_{a,\ell},n_{b,\ell},N_{1,\ell}) + \log Z(0;n_{a,\ell},n_{b,\ell},N_{1,\ell})\Bigr) - \frac{(\delta-m)^2}{2\sigma^2}\,.
\end{equation}
Each summand is concave, as minus a cumulant generating function, and the prior term makes $g_t$ strictly concave, so Appendix~\ref{app:mix-how} applies verbatim, with $g_t'(\delta)=\sum_{\ell\leq t}(Y_{a,\ell}-\E_\delta[K_\ell])-(\delta-m)/\sigma^2$ and $g_t''(\delta)=-\sum_{\ell\leq t}\operatorname{Var}_\delta[K_\ell]-1/\sigma^2$ for $K_\ell\sim\textup{FN}(n_{a,\ell},n_{b,\ell},N_{1,\ell},\delta)$. Two features distinguish Bayes Cond-I from Bayes Cond-II below. First, the partition functions in \eqref{eq:seq-cond-I-integrand} are those of the \emph{individual} batches, so that for batches of moderate size they are short sums that can be evaluated exactly on the log scale. Second, each factor $M_t/M_{t-1}$ is a sequential e-variable by construction, so no normalizing constant is required. The only price is that the integrand accumulates: with the adaptive rule of Appendix~\ref{app:mix-how} the nodes move with $t$, so the $t$ partition functions in \eqref{eq:seq-cond-I-integrand} have to be re-evaluated at the new nodes (for constant batch sizes, $Z(\delta;n_a,n_b,k)$ takes at most $n_a+n_b+1$ distinct values, so this cost does not grow with $t$). Alternatively, the integral may be evaluated on a fixed grid $\delta_1<\ldots<\delta_J$ carrying the discretized prior: the grid weights are then updated by the factor $S_{\cond(\delta_j)}(B_t)$ at every batch, the normalizing constant of this update is exactly $M_t/M_{t-1}$ under the discretized prior, and only the partition function of the \emph{current} batch is evaluated at each round. Our implementation follows the first route: at every $t$ the integral of \eqref{eq:seq-cond-I-integrand} is recomputed with the adaptive rule, with loss up to a quadrature error.

\subsection{Bayes Cond-II: reduction to mixture integrals}\label{app:mix-why}

Bayes Cond-II reports the normalized increments \eqref{eq:bayes-cond-II-sequential-evariables}, whose normalizing constants $c_t$ in \eqref{eq:normalizing-constants-for-bayes-cond-II} are worst-case conditional expectations under the null. Since $S_{\cond(W)}(B^{t-1})$ is $\calF_{t-1}$-measurable and strictly positive, it factors out of \eqref{eq:normalizing-constants-for-bayes-cond-II},
\begin{equation}\label{eq:mix-ct-factorization}
	c_t = \frac{\widetilde c_t}{S_{\cond(W)}(B^{t-1})}\,,
	\qquad
	\widetilde c_t := \sup_{P\in\calP}\,\E_{B_t\sim P}\bigl[S_{\cond(W)}(B^{t}) \bigm| B^{t-1}\bigr]\,,
\end{equation}
so that $S'_{\cond(W)}(B^t)=S_{\cond(W)}(B^t)/\widetilde c_t$: normalizing the increment is the same as normalizing the mixture e-variable of the cumulative table, and the computational difficulty becomes the efficient evaluation of its worst-case null expectation $\widetilde c_t$. For the first batch no maximization is needed, since $\widetilde c_1=1$.

Under the null and given the past, the current batch consists of two independent binomials with a common success probability, denoted $\mu$ in this appendix ($\theta_0$ in Section~\ref{sec:model}); since the expectation below is a polynomial in $\mu$, the supremum over $\mu\in(0,1)$ equals the maximum over $[0,1]$. Write $\widetilde B_t(i,j)$ for the batch in which group $a$ has $i$ ones and group $b$ has $j$, and
\begin{equation*}\label{eq:mix-candidate}
	V_t(i,j) := S_{\cond(W)}\bigl(B^{t-1},\widetilde B_t(i,j)\bigr)
	= \int_\R S_{\cond(\delta)}\bigl(B^{t-1},\widetilde B_t(i,j)\bigr)\diff W(\delta)
\end{equation*}
for the mixture e-variable of the cumulative table that would then arise; each $V_t(i,j)$ is an integral of the form~\eqref{eq:mix-target} for the table with margins $(n_a^t,n_b^t,N_1^{t-1}+i+j)$ and count $Y_a^{t-1}+i$: the past batches enter through the margins and the count only. The supremum in \eqref{eq:mix-ct-factorization} is over $\mu$ only,
\begin{equation}\label{eq:mix-f-of-mu}
	\widetilde c_t = \sup_{\mu\in[0,1]} f_t(\mu)\,,
	\qquad
	f_t(\mu) = \sum_{i=0}^{n_{a,t}}\sum_{j=0}^{n_{b,t}}
	\binom{n_{a,t}}{i}\binom{n_{b,t}}{j}\,\mu^{i+j}(1-\mu)^{n_{a,t}+n_{b,t}-i-j}\,V_t(i,j)\,.
\end{equation}
The binomial coefficients depend on the current group sizes only and, for constant batch sizes, are formed once. The cost lies in the $(n_{a,t}+1)(n_{b,t}+1)$ candidate scores $V_t(i,j)$: each is an integral over the cumulative table, whose margins grow with $t$, and all of them are recomputed at every step, since the past table changes. Once they are known, the observed $S_{\cond(W)}(B^t)=V_t(Y_{a,t},Y_{b,t})$ is among them. The work per batch thus factorizes as
\begin{equation*}\label{eq:norm-cost}
	\underbrace{(n_{a,t}+1)(n_{b,t}+1)}_{\text{candidates}}
	\;\times\;
	\underbrace{\bigl(J+\#\text{Newton steps}\bigr)}_{\text{evaluations of }\log Z\text{ per candidate}}
	\;\times\;
	\underbrace{\text{cost of one }\log Z(\,\cdot\,;n_a^t,n_b^t,\cdot)}_{O(1)\text{ by Appendix~\ref{app:normalization-constants}}}\,,
\end{equation*}
where the Newton steps require the first two derivatives of $\log Z$ in place of $\log Z$ itself. The first two factors do not depend on $t$: for illustration, group sizes $20+20$ over $1000$ batches give $441$ candidates per batch and, with $J=32$ and three or four Newton steps, about $36$ evaluations of $\log Z$ or its derivatives per candidate, that is $441\times36\approx1.6\cdot10^{4}$ evaluations per batch and $1.6\cdot10^{7}$ over the run. Without Appendix~\ref{app:normalization-constants}, the third factor would grow linearly in $t$ and dominate.

\subsection{Bayes Cond-II: maximization over the null mean}\label{app:mix-sup}

Grouping the outcomes in \eqref{eq:mix-f-of-mu} by their total $k=i+j$ exhibits $f_t$ as a Bernstein polynomial of degree $q:=n_{a,t}+n_{b,t}$,
\begin{equation*}\label{eq:mix-bernstein}
	f_t(\mu) = \sum_{k=0}^{q}\beta_k\,b_{k,q}(\mu)\,,
	\qquad
	\beta_k := \binom{q}{k}^{-1}\!\!\sum_{i+j=k}\binom{n_{a,t}}{i}\binom{n_{b,t}}{j}V_t(i,j)\,,
\end{equation*}
with $b_{k,q}(\mu):=\binom{q}{k}\mu^{k}(1-\mu)^{q-k}$ the Bernstein basis,
whose derivative is again a Bernstein polynomial, $f_t'(\mu)=q\sum_{k=0}^{q-1}(\beta_{k+1}-\beta_k)\,b_{k,q-1}(\mu)$. By the variation-diminishing property of the Bernstein basis \citep{Far12Bernstein}, $f_t'$ has at most as many zeros in $(0,1)$ as the sequence $(\beta_{k+1}-\beta_k)_{k}$ has sign changes, say $\nu$, and $\nu$ is obtained in $O(q)$ operations. This certifies the maximization at run time. If $\nu=0$, $f_t$ is monotone and $\widetilde c_t=\max\{\beta_0,\beta_q\}$. If $\nu=1$ with the differences going from nonnegative to nonpositive, then $f_t'$ is positive near $0$ and negative near $1$, so $f_t$ has exactly one stationary point in $(0,1)$, a maximum, which bisection on the sign of $f_t'$ locates to machine precision in about fifty steps of $O(q)$ each; if the differences go from nonpositive to nonnegative the stationary point is a minimum and the supremum is again attained at an endpoint. Since the $\beta_k$ are fixed once the $V_t(i,j)$ are known, no further integration is involved, and a whole maximization costs a few thousand elementary operations.

Whether $\nu\leq1$ holds depends on the prior. For a fixed $\delta\neq0$, that is, for the oracle version of Cond-II, the coefficient sequence $(\beta_k)$ is weakly unimodal for all group sizes, so that $\nu\leq 1$ always holds. After mixing over $\delta$ this is no longer guaranteed: with a standard Gaussian prior the coefficients can have two humps, for instance for $(n_a^{t-1},n_b^{t-1},n_{a,t},n_{b,t})=(2,2,1,4)$ with past counts $(Y_a^{t-1},Y_b^{t-1})=(1,1)$. Unimodality does survive the mixing when the past table is an integer multiple of the current batch, $(n_a^{t-1},n_b^{t-1})=(d\cdot n_a, d\cdot n_b)$ for some fixed constant $n_a,n_b$  and $d\in\N$, which is the case at every round $t\geq2$ when the batch sizes are constant, as in all simulations of Section~\ref{sec:comparison}; in that case one also has the localization $\lvert\mu^{*}-N_1^{t-1}/n^{t-1}\rvert\leq 1/q$ for the maximizer $\mu^*$. We have verified the GPT-generated proofs of these three statements but have chosen to omit them here for readability.
As noted in Appendix~\ref{app:cond-II}, Bayes Cond-II mixes with respect to the initial prior only, which we take to be a standard Gaussian. Since, moreover, the batch sizes are constant in all our experiments, $\nu\leq1$ holds at every round, and $\widetilde c_t$ is always either attained at an endpoint or located by the bisection described above. We do not consider designs with varying batch sizes, in which $\nu>1$ may occur as in the example above: the bisection is then not guaranteed to find the supremum, and an underestimated $\widetilde c_t$ would invalidate the e-variable~\eqref{eq:bayes-cond-II-sequential-evariables}.

\end{document}